\documentclass[%
 reprint,
superscriptaddress,
nofootinbib,
 amsmath,amssymb,
 aps,
 prd,
]{revtex4-2}

\usepackage[usenames,dvipsnames]{xcolor}
\clearpage{}%
\newcommand{\rs}{r_{*}}
\newcommand{\rp}{r_{+}}
\newcommand{\rminus}{r_{-}}
\newcommand{\diff}{{\rm d}}
\newcommand{\bigO}{\mathcal{O}}
\newcommand{\julia}{\texttt{julia}}
\newcommand{\GSNCode}{\texttt{GeneralizedSasakiNakamura.jl}}
\newcommand{\SWSHCode}{\texttt{SpinWeightedSpheroidalHarmonics.jl}}
\newcommand{\KGCode}{\texttt{KerrGeodesics.jl}}
\newcommand{\GenericITP}{\texttt{GenericITP.jl}}
\newcommand{\App}{Appendix}
\renewcommand{\Re}{\operatorname{Re}}

\usepackage{graphicx}%
\graphicspath{{./}{figures/}}
\usepackage[caption=false,labelformat=simple]{subfig}

\usepackage{dcolumn}%
\usepackage{booktabs}
\usepackage{bm}%
\usepackage[ruled,vlined,linesnumbered]{algorithm2e}
\usepackage{hyperref}%
\usepackage{orcidlink}%
\hypersetup{
	colorlinks=true,
	citecolor=NavyBlue,
	linkcolor=NavyBlue,
	urlcolor=NavyBlue,
}
\usepackage{cancel}
\usepackage{slashed}
\allowdisplaybreaks[4]
\usepackage[normalem]{ulem}
\usepackage{braket}
\usepackage{nicefrac}
\usepackage[acronym]{glossaries}
\newacronym{GSN}{GSN}{generalized Sasaki--Nakamura}
\newacronym{SN}{SN}{Sasaki--Nakamura}
\newacronym{NP}{NP}{Newman--Penrose}
\newacronym{BH}{BH}{black hole}
\newacronym{LSO}{LSO}{last stable orbit}
\newacronym{SMBH}{SMBH}{supermassive black hole}
\newacronym{IMBH}{IMBH}{intermediate-mass black hole}
\newacronym{LR}{LR}{light ring}
\newacronym{NR}{NR}{numerical relativity}
\newacronym{ITP}{ITP}{inspiral-transition-to-plunge}
\newacronym{GW}{GW}{gravitational wave}
\newacronym{ODE}{ODE}{ordinary differential equation}
\newacronym{EMRI}{EMRI}{extreme mass-ratio inspiral}
\newacronym{BHPT}{BHPT}{black hole perturbation theory}
\newacronym{LISA}{LISA}{Laser Interferometer Space Antenna}
\newacronym{ISCO}{ISCO}{innermost stable circular orbit}
\newacronym{ISSO}{ISSO}{innermost stable spherical orbit}
\newacronym{ISEM}{ISEM}{iterative series expansion matching}
\newacronym{IBP}{IBP}{integration by parts}
\newacronym{SWSH}{SWSH}{spin-weighted spheroidal harmonic}
\newacronym{BL}{BL}{Boyer--Lindquist}
\newacronym{FT}{FT}{Fourier transform}
\newacronym{QNM}{QNM}{quasinormal mode}
\newacronym{SF}{SF}{self force}
\newacronym{PN}{PN}{post-Newtonian}
\newacronym{GL}{GL}{Gauss--Legendre}
\newacronym{CC}{CC}{Clenshaw--Curtis}

\usepackage{amsfonts}
\usepackage{mathrsfs}

\makeatletter
\newcommand*{\glsplainhyperlink}[2]{%
  \colorlet{currenttext}{.}%
  \colorlet{currentlink}{\@linkcolor}%
  \hypersetup{linkcolor=currenttext}%
  \hyperlink{#1}{#2}%
  \hypersetup{linkcolor=currentlink}%
}
\let\@glslink\glsplainhyperlink
\makeatother

\begin{document}

\title{Waveform Modeling of Generic Inspiral-Transition-to-Plunge into Kerr Black Holes}
\author{Yucheng Yin\,\orcidlink{0009-0000-1715-731X}}
\email{yyin@caltech.edu}
\affiliation{Leinweber Forum for Theoretical Physics, California Institute of Technology, Pasadena, CA 91125, USA}
\author{Rico K. L. Lo\,\orcidlink{0000-0003-1561-6716}}
\affiliation{%
Institute for Cosmic Ray Research, The University of Tokyo, Chiba 277-8582, Japan
}%

\date{\today}%

\begin{abstract}
We compute the gravitational waves emitted by a particle on a generic \gls{ITP} trajectory around a Kerr black hole, built with a radiation profile that distributes the orbit-averaged fluxes over each radial cycle. We anchor the trajectory at the last apocenter and evolve it forward to the horizon and backward into the adiabatic inspiral. This captures the details of the dynamics, such as zoom-whirl, during the transition of eccentric orbits. The waveform is computed using the newly developed integration by parts method in Sasaki--Nakamura formalism in the frequency domain. With several numerical algorithms implemented, a single $(\ell,m)$ mode waveform takes about $30\,$s. Our code is publicly available as \GenericITP. We present a detailed study of a fiducial generic \gls{ITP} waveform and scan the parameter space over eccentricity, inclination, spin, mass ratio, and orbital phases. Finally, we discuss the robustness of the \gls{ITP} model and its future extensions.
\end{abstract}

\maketitle
\glsresetall

\section{Introduction}

\Glspl{EMRI} are one of the important targets of the \gls{LISA} mission~\cite{LISA:2017pwj,Colpi:2024xhw,Amaro-Seoane:2007osp,Berry:2019wgg,LISA:2022yao}. A stellar-mass compact object can be captured by a \gls{SMBH} in a galactic nucleus. As it loses energy and angular momentum by emitting \glspl{GW}, it can inspiral over $10^4$--$10^5$ orbital cycles before plunging into the \gls{SMBH}~\cite{Babak:2017tow,Gair:2017ynp}. The signal can remain in the \gls{LISA} band for years and carries rich information about the \gls{SMBH} and its environment~\cite{Babak:2017tow,Berti:2005ys,Yin:2024nyz,Peng:2024wqf}. The subsequent ringdown can be used for \gls{BH} spectroscopy~\cite{Berti:2009kk,Berti:2025hly,Cardoso:2016rao}.

The inspiral is usually studied with \gls{BHPT}, where the small body is treated as a perturbation of the Kerr spacetime. Its orbit is driven by the gravitational \gls{SF}. With the two-timescale expansion, one evolves the orbit using the orbit-averaged fluxes at adiabatic and even higher post-adiabatic orders~\cite{Mino:2003yg,Hinderer:2008dm,Hughes:2021exa,Isoyama:2021jjd,Pound:2021qin,Barack:2018yvs,Wardell:2021fyy}.
Fast waveform models based on this expansion have been developed for data analysis~\cite{Chua:2020stf,Katz:2021yft,Speri:2023jte,Chapman-Bird:2025xtd,LISAConsortiumWaveformWorkingGroup:2023arg}. However, the expansion is valid only before the orbit reaches the separatrix. Near the \gls{LSO}, the orbital timescale and the radiation-reaction timescale are no longer well separated~\cite{Ori:2000zn,Buonanno:2000ef,Compere:2021zfj}. The transition from the inspiral to the plunge thus needs a separate treatment. During the transition, the particle crosses the separatrix. Later, it passes the \gls{LR} and falls into the horizon.

For \glspl{EMRI} formed through two-body relaxation, the distribution of the eccentricity at plunge peaks around $0.2$ and up to $20\%$ of them may plunge with $e>0.5$~\cite{Mancieri:2025cmx}. The fraction is small but not negligible. Other channels, such as the Kozai--Lidov mechanism induced by a companion \gls{IMBH} and other many-body dynamical processes around a \gls{SMBH}, can lead to even higher eccentricities~\cite{Chen:2010wy,Mazzolari:2022cho,Naoz:2023hpz,Amaro-Seoane:2012jcd}. These dynamical processes are expected to be nearly isotropic, so the orbit is in general also inclined with respect to the spin of the \gls{SMBH}, which leads to a diverse transition morphology.

The transition was first studied by Ori and Thorne for circular equatorial orbits~\cite{Ori:2000zn}, and was later refined in Refs.~\cite{Buonanno:2000ef,Kesden:2011ma,Burke:2019yek,Compere:2019cqe,Compere:2021zfj,Kuchler:2024esj,Honet:2025dho,Rom:2022uvv,Mummery:2022ana,RibesMetidieri:2026tat,Mukherjee:2022pwd}. Since then, the \gls{ISCO} plunge has been used in many studies of the ringdown, including the excitation of \glspl{QNM}~\cite{Hadar:2009ip,Hadar:2011vj,Folacci:2018cic,Watarai:2024huy,DellaRocca:2025zbe} and, more recently, the direct wave~\cite{Oshita:2025qmn,Lu:2025vol,Ma:2026qbq,Ma:2026hcb,Su:2026gmp,Sun:2026mto,Cheung:2026gfd,Weller:2026wjh,Nakamoto:2026rah,Prasad:2026tqs,Dyer:2026sox,Shi:2026ugj,Laeuger:2026nqk,Kuntz:2026crc,Abedi:2026mun}. Apte and Hughes extended the transition to include orbital inclination, where the small body plunges from the \gls{ISSO}~\cite{Apte:2019txp,Hughes:2019zmt,Lim:2019xrb,Lim:2022veo,Nagni:2025cdw}. More recently, \gls{ITP} with eccentricity has also been studied~\cite{OShaughnessy:2002tbu,Becker:2024xdi,Becker:2025zzw,Albanesi:2021rby,Albanesi:2023bgi,Faggioli:2025hff,Lhost:2024jmw}.\footnote{Reference~\cite{Barack:2026iej}, which appeared at the same time as this work, constructs a similar transition for eccentric equatorial orbits with matched asymptotic expansions and the actual \gls{SF}. Its follow-up, Ref.~\cite{Lhost:2026tpII}, computes the corresponding waveforms in Schwarzschild limit.} New features appear when including inclination and eccentricity. With inclination, the relative amplitudes of the \glspl{QNM} change, and the $m\neq\ell$ modes can become dominant~\cite{Lim:2019xrb,Hughes:2019zmt,Nagni:2025cdw}. With eccentricity, the late-time tail has been found to be enhanced~\cite{Islam:2024vro,Islam:2025wci,DeAmicis:2024not}. The plunge was also found to depend on the radial phase at the start of the transition~\cite{Becker:2024xdi,Becker:2025zzw,Faggioli:2025hff}. A similar dependence on the mean anomaly appears in \gls{NR} simulations of comparable-mass binaries~\cite{Nee:2025ecc}, which suggests that it is a general feature of eccentric mergers. For generic \gls{ITP} with both eccentricity and inclination, there is only one early work studying the trajectory numerically~\cite{Sundararajan:2008bw}. 

To extend the transition to generic orbits, we need to solve two problems. We must first construct the trajectory. Existing models of eccentric transitions evolve the orbit with averaged fluxes. Near the \gls{LSO}, however, the particle can whirl near the pericenter of an eccentric orbit for several azimuthal cycles and emit most of the energy radiated per radial cycle there. The averaged fluxes do not capture this, so the trajectory can become sensitive to where the transition starts~\cite{Becker:2024xdi}. Besides, the averaged fluxes are also hard to compute. Near the separatrix, a highly eccentric and inclined orbit requires summing up millions of discrete Fourier modes.

The second problem is the calculation of the waveform. In \gls{BHPT}, the waveform is extracted from the Weyl scalar $\psi_4$, which satisfies the Teukolsky equation sourced by the particle~\cite{Teukolsky:1973ha}. In the \gls{BL} coordinates, the equation separates into a radial \gls{ODE} and an angular equation whose solutions are the \glspl{SWSH}. In the frequency domain, one solves the radial equation for each frequency and obtains the time-domain waveform through an inverse \gls{FT}. This approach has been used for \gls{ISCO} plunges and radial infall~\cite{Cardoso:2002jr,Hadar:2011vj,Mino:2008at,Folacci:2018cic,Yin:2025kls}. For eccentric plunges, previous works used time-domain Teukolsky codes to calculate the waveforms~\cite{Sundararajan:2007jg,Sundararajan:2010sr,Harms:2014dqa,Becker:2025zzw,Faggioli:2025hff,Nagni:2025cdw,Albanesi:2021rby,Albanesi:2023bgi,Albanesi:2026qtx}. These calculations are expensive, so a scan over the parameter space is computationally prohibitive. A frequency-domain calculation can be faster and more precise, but the standard treatment in the Teukolsky formalism has several numerical difficulties, such as cancellation between large terms near the horizon and highly oscillatory integrands~\cite{Poisson:1996ya,Campanelli:1997sg,Srivastava:2021uku,Yin:2025kls}.

Our recent work on the \gls{GSN} formalism provides the tools for both problems~\cite{Lo:2023fvv,Yin:2025kls,Lo:2025njp,Lo:2025lpo}. With the \gls{IBP} method and a newly developed \gls{ISEM} radial solver inspired by Ref.~\cite{Jiang:2025mna}, the source integral can be computed with both high precision and speed. The same method is also used to accelerate the computation of fluxes of generic orbits near the \gls{LSO}. With these tools, we extend the \gls{ITP} model to generic orbits in this paper. The code is publicly available as the \julia\ package \GenericITP\footnote{\url{https://github.com/CuberYyc808/GenericITP.jl}}, which constructs an \gls{ITP} trajectory in about $0.1\,$s and calculates a single $(\ell,m)$ mode waveform in about $30\,$s. In this work, we present the method and the \gls{ITP} waveforms. We dig into the \gls{QNM} excitation and the late-time tails in two companion Letters respectively~\cite{CompanionQNM,CompanionTail}.

This paper is organized as follows. In Sec.~\ref{sec:itp}, we construct the \gls{ITP} trajectory. In Sec.~\ref{sec:waveform}, we review the \gls{SN}-\gls{IBP} formalism for the waveform calculation. In Sec.~\ref{sec:numerics}, we introduce the numerical algorithms and the \GenericITP\ package. We present the waveforms in Sec.~\ref{sec:results} and discuss the robustness of the model in Sec.~\ref{sec:discussion}. Finally, we conclude in Sec.~\ref{sec:conclusions}. Throughout this paper, we use geometric units $G=c=1$ and set the mass of the Kerr \gls{SMBH} to $M=1$.

\section{Construction of \gls{ITP} trajectories}
\label{sec:itp}

In this section, we construct the \gls{ITP} trajectory of a particle on a generic orbit around a Kerr \gls{BH}, with both eccentricity and inclination. This trajectory is the input for the waveform calculation in the next section. Far from the \gls{LSO}, the orbit evolves adiabatically and the evolution is well described by orbit-averaged fluxes. Near the separatrix, however, the particle can whirl near the pericenter for several azimuthal cycles if the orbit is eccentric. If the energy, angular momentum, and Carter constant radiated during the whirl are enough to carry the particle across the separatrix, it plunges. Otherwise, it returns to the apocenter. Therefore, the orbit-averaged fluxes are not enough to resolve the process. How the radiation is distributed within a single radial cycle becomes important.

We first review Kerr geodesics and separatrixes, and explain why the transition of an eccentric orbit is sensitive to where it begins. We then model the radiation profile over a radial cycle by distributing the orbit-averaged fluxes along the orbit. Next, we take the last apocenter as the anchor of the transition and evolve the orbit forward into the plunge and backward to the adiabatic inspiral. Finally, we parameterize the \gls{ITP} trajectory using six parameters at the anchor.

\subsection{The difficulties in eccentric transitions}

Let us consider a test particle of mass $\mu\to0$ following a geodesic in a Kerr spacetime. Using the Mino time $\lambda$ defined by $\diff\lambda=\diff\tau/\Sigma$ with $\Sigma=r^2+a^2\cos^2\theta$, the geodesic equations are~\cite{Carter:1968rr,Mino:2003yg,Fujita:2009bp}
\begin{subequations}\label{Eq.4velocities}
    \begin{align}
        \frac{\diff t}{\diff\lambda}&=-a\left(a\mathcal{E}\sin^2\theta-\mathcal{L}_z\right)+\frac{r^2+a^2}{\Delta}P(r),\label{eq:itp_time}\\
        \left(\frac{\diff r}{\diff\lambda}\right)^2&=R(r),\label{eq:itp_radial}\\
        \left(\frac{\diff\theta}{\diff\lambda}\right)^2&=\Theta(\theta),\label{eq:itp_polar}\\
        \frac{\diff\varphi}{\diff\lambda}&=-\left(a\mathcal{E}-\frac{\mathcal{L}_z}{\sin^2\theta}\right)+\frac{a}{\Delta}P(r),\label{eq:itp_azimuthal}
    \end{align}
\end{subequations}
where
\begin{subequations}\label{Eq.4veloFunctions}
    \begin{align}
        &P(r)=\mathcal{E}(r^2+a^2)-a\mathcal{L}_z,\label{eq:itp_P}\\
        &R(r)=P^2-\Delta\left[r^2+\left(\mathcal{L}_z-a\mathcal{E}\right)^2+\mathcal{Q}\right],\label{eq:itp_radial_potential}\\
        &\Theta(\theta)=\mathcal{Q}-\cos^2\theta\left[a^2\left(1-\mathcal{E}^2\right)+\frac{\mathcal{L}_z^2}{\sin^2\theta}\right],\label{eq:itp_polar_potential}\\
        &\Delta=(r-\rp)(r-\rminus),\quad r_\pm=1\pm\sqrt{1-a^2}.
    \end{align}
\end{subequations}
Here $\mathcal{E}\equiv E/\mu$, $\mathcal{L}_z\equiv L_z/\mu$, and $\mathcal{Q}\equiv Q/\mu^2$ are the rescaled orbital energy, axial angular momentum, and Carter constant, respectively. For a bound \gls{EMRI} orbit, these constants can also be expressed in terms of the semi-latus rectum $p$, eccentricity $e$, and inclination parameter $x\equiv\cos\theta_{\rm inc}$~\cite{W_Schmidt_2002,Stein:2019buj}.

The roots of $R(r)=0$ determine the type of an orbit. For the trajectories considered here with $\mathcal{E}<1$, there are either four real roots, $r_1<\rp<r_2<r_3<r_4$, or two real roots, $r_1<\rp<r_4$, and a complex conjugate pair, $r_2=\bar{r}_3$~\cite{Dyson:2023fws}. Both cases can occur in the transition. Here we first focus on the four-real-root case for illustration. Outside the horizon, $R(r)\geq0$ restricts the motion to $r\in[\rp,r_2]\cup[r_3,r_4]$. During the inspiral, the particle oscillates in the outer interval between the pericenter $r_3=p/(1+e)$ and the apocenter $r_4=p/(1-e)$. For $e=0$, we have $r_3=r_4$ and the orbit is spherical, or circular in the equatorial case ($x=\pm1$). As radiation reaction slowly changes $\mathcal{E}$, $\mathcal{L}_z$, and $\mathcal{Q}$, the orbit inspirals and the gap between $r_2$ and $r_3$ narrows. At the separatrix, $p=p_{\rm sep}(a,e,x)$ and $r_2$ coincides with $r_3$~\cite{Levin:2008yp,Stein:2019buj}. The orbit is then unstable, and a small perturbation from radiation reaction can carry the particle from the bound branch $[r_3,r_4]$ to the plunging branch $[\rp,r_2]$.

Previous works have shown that ``\textit{circular orbits remain circular under radiation reaction}''~\cite{Apostolatos:1993nu,Ryan:1995xi,Kennefick:1995za}. We can use the Ori--Thorne prescription for the transition from \glspl{ISCO} to plunge~\cite{Ori:2000zn} and the Apte--Hughes prescription for the transition from \glspl{ISSO}~\cite{Apte:2019txp}. For eccentric equatorial orbits, Becker and Hughes found that the final trajectory depends weakly on where the transition ends but more strongly on where it begins~\cite{Becker:2024xdi}. This is because the averaged fluxes do not resolve the fact that the particle radiates least near the apocenter $r_4$ and most near the pericenter $r_3$, where it can spend several azimuthal cycles whirling near $r_3$ before moving back to $r_4$~\cite{Cutler:1994pb,PhysRevD.66.044002}.

At the separatrix, the energy is related to the other two constants by $\mathcal{E}=\mathcal{E}_{\rm sep}(a,\mathcal{L}_z,\mathcal{Q})$, with
\begin{equation}\label{eq:itp_separatrix_energy}
    \mathcal{E}_{\rm sep}^2=1-\frac{1-e^2}{(3-e)\,p_{\rm sep}}\left[2-\frac{a^2\mathcal{Q}\,(1-e)(1+e)^2}{p_{\rm sep}^3}\right].
\end{equation}
We derive Eq.~\eqref{eq:itp_separatrix_energy} in \App~\ref{app:itp_separatrix}. For a particle just outside the separatrix with the orbital constants $(\mathcal{E},\mathcal{L}_z,\mathcal{Q})$, we define
\begin{equation}\label{eq:itp_energy_offset}
    \delta\mathcal{E}=\mathcal{E}-\mathcal{E}_{\rm sep}(a,\mathcal{L}_z,\mathcal{Q}).
\end{equation}
The whirl timescale is given by
\begin{equation}\label{eq:itp_whirl_time}
    \Delta t_{\rm whirl}\approx \frac{\Gamma(r_2)}{\sqrt{R''(r_2)/2}}\ln\frac{1}{|\delta\mathcal{E}|},
\end{equation}
where $\Gamma(r_2)$ is $\diff t/\diff\lambda$ at $r=r_2$ averaged over one polar period, which gives the transformation from Mino time $\lambda$ to coordinate time $t$. We derive Eq.~\eqref{eq:itp_whirl_time} in \App~\ref{app:itp_whirl}. The logarithmic growth of the whirl duration near the separatrix explains why the transition is so sensitive for an eccentric orbit~\cite{PhysRevD.66.044002,OShaughnessy:2002tbu}. The closer the particle comes to the separatrix, the longer it whirls and radiates near pericenter. If it loses enough energy to close the gap between $r_3$ and $r_2$ before completing the radial cycle $r_4\to r_3\to r_4$, it plunges to $\rp$ without returning to $r_4$.

\subsection{The radiation profile}

To resolve the orbital evolution in the last few cycles before plunge, we need to know the radiation profile over one orbit, especially over one radial cycle. We start from Eq.~\eqref{eq:itp_radial}, which gives the \textit{on-shell} condition for a self-consistent trajectory. Differentiating it with respect to $\lambda$ and including the radial \gls{SF} gives
\begin{equation}\label{eq:itp_radial_acceleration}
    \frac{\diff^2r}{\diff\lambda^2}=\frac{1}{2}\frac{\partial R}{\partial r}+\tilde{f}^{r},
\end{equation}
where $\tilde{f}^r=\Sigma^2 f^r$ and $f^\mu=u^\nu\nabla_\nu u^\mu$ is the \gls{SF} defined with respect to the proper time $\tau$. In the absence of radiation reaction, $f^r=0$. Motivated by the time-reversal symmetry of the first-order dissipative \gls{SF} under $(t,\varphi)\to(-t,-\varphi)$~\cite{Mino:2003yg,Hinderer:2008dm}, we model the radial force as
\begin{equation}\label{eq:itp_radial_force}
    \tilde{f}^{r}=k_R\frac{\diff\mathcal{E}}{\diff\lambda}\frac{\diff r}{\diff\lambda},
\end{equation}
where $k_R$ is a normalization constant. This prescription scales with the instantaneous orbital energy flux and vanishes at radial turning points, capturing the feature of the dissipative \gls{SF}.

The evolving orbit must also satisfy the \textit{on-shell} condition. Accounting for the dependence of $R$ on $\mathcal{E}$, $\mathcal{L}_z$, and $\mathcal{Q}$ gives
\begin{equation}\label{eq:itp_on_shell}
    \tilde{f}^r=\frac{1}{2}\frac{\diff\lambda}{\diff r}\left(\frac{\partial R}{\partial\mathcal{E}}\frac{\diff\mathcal{E}}{\diff\lambda}+\frac{\partial R}{\partial\mathcal{L}_z}\frac{\diff\mathcal{L}_z}{\diff\lambda}+\frac{\partial R}{\partial\mathcal{Q}}\frac{\diff\mathcal{Q}}{\diff\lambda}\right).
\end{equation}
Once $\tilde{f}^r$ is specified, only two of the three instantaneous fluxes $\diff\mathcal{E}/\diff\lambda$, $\diff\mathcal{L}_z/\diff\lambda$, $\diff\mathcal{Q}/\diff\lambda$ are free. Prescribing all three fluxes independently would generally make the force $\tilde{f}^r$ diverges as $\diff r/\diff\lambda\to0$ near a turning point. 

While the instantaneous fluxes vary along the orbit, their long-time averages can be computed from the radiation reaction~\cite{Mino:2003yg,Sago:2005fn}. For the energy flux, the balance law gives
\begin{equation}\label{eq:itp_energy_balance}
    \left\langle\frac{\diff \mathcal{E}}{\diff\lambda}\right\rangle=\Gamma\langle\dot{\mathcal{E}}\rangle=-\Gamma\left(\langle\dot{\mathcal{E}}\rangle^\infty+\langle\dot{\mathcal{E}}\rangle^{\rm H}\right),
\end{equation}
where $\langle\dot{\mathcal{E}}\rangle^\infty$ and $\langle\dot{\mathcal{E}}\rangle^{\rm H}$ are the energy fluxes to infinity and through the horizon, averaged in coordinate time, respectively. The Mino time orbital average $\langle\dots\rangle$ is defined by
\begin{equation}\label{eq:itp_torus_average}
    \langle F\rangle=\frac{1}{(2\pi)^2}\int_0^{2\pi}\diff q_r\int_0^{2\pi}\diff q_\theta F(q_r,q_\theta),
\end{equation} 
where $q_r$ and $q_\theta$ are the radial and polar phases in Mino time, respectively, which can be obtained by solving the geodesic equations~\cite{Drasco:2005kz}.

To resolve the instantaneous fluxes during an eccentric orbit, we distribute the averaged fluxes along the orbit. The rates of change of $\mathcal{E}$ and $\mathcal{Q}$ are given by
\begin{align}
    &\frac{\diff\mathcal{E}}{\diff\lambda}=\sigma(r)\left\langle\frac{\diff \mathcal{E}}{\diff\lambda}\right\rangle\frac{s_E\diff t/\diff\lambda}{\langle s_E\diff t/\diff\lambda\rangle},\label{eq:itp_energy_evolution}\\*
    &\frac{\diff\mathcal{Q}}{\diff\lambda}=\sigma(r)\left\langle\frac{\diff \mathcal{Q}}{\diff\lambda}\right\rangle\frac{s_L\diff t/\diff\lambda}{\langle s_L\diff t/\diff\lambda\rangle},\label{eq:itp_carter_evolution}
\end{align}
where $\sigma(r)=1$ before the transition is complete and smoothly switches off the fluxes during the plunge. The profile functions $s_E$ and $s_L$ are normalized by their averages over the orbit. We use the instantaneous Peters--Mathews quadrupole loss profiles for energy and angular momentum~\cite{Peters:1963ux,Peters:1964zz,Kidder:1995zr}, which are given by
\begin{align}
    &s_E=\frac{12v^2-11\dot{r}^2}{r^4},\label{eq:itp_energy_profile}\\
    &s_L=\frac{2v^2r-3\dot{r}^2r+2}{r^4},\label{eq:itp_angular_momentum_profile}
\end{align}
where $v^2=\dot{r}^2+r^2\dot{\theta}^2+r^2\sin^2\theta\,\dot{\varphi}^2$. 

In the Newtonian limit the orbital plane is fixed, so $\dot{\mathcal{Q}}=2(\mathcal{Q}/\mathcal{L})\dot{\mathcal{L}}$, where $\mathcal{L}$ is the total orbital angular momentum. Thus $\dot{\mathcal{Q}}$ shares the angular momentum loss profile $s_L$ over a radial cycle. Here we prescribe $\diff\mathcal{E}/\diff\lambda$ and $\diff\mathcal{Q}/\diff\lambda$ instead of $\diff\mathcal{L}_z/\diff\lambda$ because $\mathcal{Q}=\dot{\mathcal{Q}}=0$ for equatorial orbits. Inferring $\dot{\mathcal{Q}}$ from $\dot{\mathcal{E}}$ and $\dot{\mathcal{L}}_z$ usually gives a nonzero result in the $|x|\to 1$ limit. We therefore prescribe the profiles for $\dot{\mathcal{E}}$ and $\dot{\mathcal{Q}}$ and solve Eq.~\eqref{eq:itp_on_shell} for $\diff\mathcal{L}_z/\diff\lambda$, which gives
\begin{equation}\label{eq:itp_lz_evolution}
    \frac{\diff\mathcal{L}_z}{\diff\lambda}=-\frac{\partial\mathcal{L}_z}{\partial R}\left(\frac{\partial R}{\partial\mathcal{E}}\frac{\diff\mathcal{E}}{\diff\lambda}+\frac{\partial R}{\partial\mathcal{Q}}\frac{\diff\mathcal{Q}}{\diff\lambda}\right)+2R\frac{\partial\mathcal{L}_z}{\partial R}\frac{\diff\mathcal{E}}{\diff\lambda}k_R.
\end{equation}
Averaging Eq.~\eqref{eq:itp_lz_evolution} using Eq.~\eqref{eq:itp_torus_average} gives
\begin{equation}\label{eq:itp_radial_force_normalization}
    \Gamma\langle\dot{\mathcal{L}}_z\rangle=-\left\langle\frac{\partial_\mathcal{E}R\frac{\diff\mathcal{E}}{\diff\lambda}+\partial_\mathcal{Q}R\frac{\diff\mathcal{Q}}{\diff\lambda}}{\partial_{\mathcal{L}_z}R}\right\rangle+k_R\left\langle\frac{2R\frac{\diff\mathcal{E}}{\diff\lambda}}{\partial_{\mathcal{L}_z}R}\right\rangle.
\end{equation}
We then obtain the constant $k_R$, as derived in \App~\ref{app:itp_onshell}. Equations~\eqref{eq:itp_energy_evolution}, \eqref{eq:itp_carter_evolution}, and~\eqref{eq:itp_lz_evolution} then give the three instantaneous radiation profiles.

\begin{figure}[htpb!]
    \centering
    \includegraphics[width=\columnwidth]{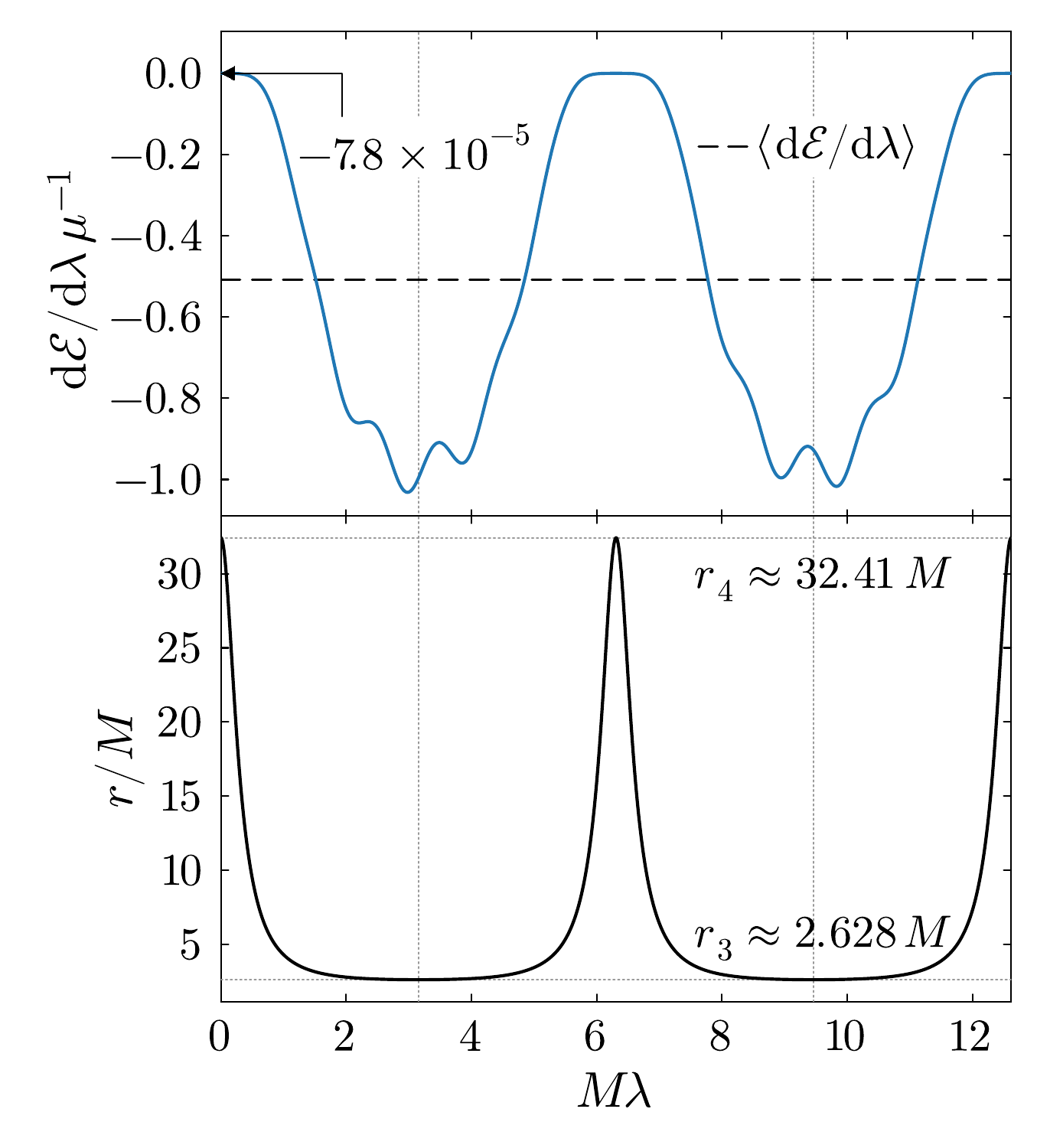}
    \caption{Instantaneous energy flux $\diff\mathcal{E}/\diff\lambda$ (top) and radial motion $r(\lambda)$ (bottom) over two radial cycles, as functions of the Mino time $\lambda$. The dashed line marks the averaged flux $\langle\diff\mathcal{E}/\diff\lambda\rangle$. The arrow marks the small but nonzero flux at the apocenter with value $-7.8\times 10^{-5}$.}
    \label{fig:itp_radiation_profile}
\end{figure}

Figure~\ref{fig:itp_radiation_profile} shows the energy flux of Eq.~\eqref{eq:itp_energy_evolution} and the radial motion over two radial cycles of a generic geodesic orbit just outside the separatrix, with $a=0.9$, $e=0.85$, $x=0.5$, and $p=p_{\rm sep}(a, e, x)+0.1=4.861968419910536$, $r_3=p/(1+e)\approx2.628$, $r_4=p/(1-e)\approx32.41$.
The constants of motion are held fixed and the trajectory starts at an apocenter with $\theta=\pi/2$ at $\lambda=0$.
We compute the averaged fluxes $\langle\diff\mathcal{E}/\diff\lambda\rangle=-\Gamma(\langle\dot{\mathcal{E}}\rangle^\infty+\langle\dot{\mathcal{E}}\rangle^{\rm H})\approx-0.5066426\,\mu$ (with $\Gamma\approx103.2232$) from Eq.~\eqref{eq:itp_energy_balance} by summing over $2\,938\,530$ discrete Fourier modes. These values are computed using the \texttt{Teukolsky\_pointparticle\_flux(a, p, e, x)} function in our \GSNCode~  package~\cite{Yin:2025kls}.\footnote{\url{https://github.com/ricokaloklo/GeneralizedSasakiNakamura.jl}} The benchmark fluxes are
\begin{equation}
    \begin{aligned}
        &\langle\dot{\mathcal{E}}\rangle^{\infty}=4.9878448\times10^{-3}\,\mu,\\
        &\langle\dot{\mathcal{E}}\rangle^{\rm H}=-7.9621861\times10^{-5}\,\mu.
    \end{aligned}
\end{equation}

In the Mino time parametrization, the particle spends most of each radial cycle near the pericenter $r_3$, where the magnitude of the instantaneous energy flux reaches about twice its orbit-averaged magnitude, while near the apocenter $r_4$ it is about $10^{-4}$ of the orbit-averaged magnitude. The small ripples around $r_3$ are caused by the polar motion from the $r^2\dot{\theta}^2+r^2\sin^2\theta\dot{\varphi}^2$ term in $v^2$, whose Mino period is about one third of the radial one in the example demonstrated here.

To summarize, by prescribing the radial force in Eq.~\eqref{eq:itp_radial_force} and the radiation profiles for $\mathcal{E}$ and $\mathcal{Q}$ in Eqs.~\eqref{eq:itp_energy_evolution} and~\eqref{eq:itp_carter_evolution} with the \textit{on-shell} condition in Eq.~\eqref{eq:itp_on_shell}, we determine the radiation profile of $\mathcal{L}_z$ in Eq.~\eqref{eq:itp_lz_evolution}. A direct \gls{SF} calculation would satisfy Eqs.~\eqref{eq:itp_radial_acceleration} and~\eqref{eq:itp_on_shell} self-consistently. Our model captures the main variation of the fluxes over a radial cycle without the cost of computing the local \gls{SF}. As a robustness check, we add a \gls{PN} correction to perturb the profiles in Eqs.~\eqref{eq:itp_energy_profile} and~\eqref{eq:itp_angular_momentum_profile}. The resulting shift in the \gls{LR} crossing time of the later plunges is stable under perturbation for various parameters. Details are given in Sec.~\ref{sec:discussion_robustness}.

\subsection{The anchor of the transition: last apocenter}
\label{sec:itp_anchor}

Although the zoom-whirl motion makes the last radial cycle hard to model, the apocenter is the least sensitive point on the orbit as shown in Fig.~\ref{fig:itp_radiation_profile}. At $r=r_4$, the particle is farthest from the potential barrier in the narrow gap $r\in[r_2,r_3]$. We therefore choose the last apocenter as the anchor and evolve the particle forward into the plunge and backward to the adiabatic inspiral~\cite{Pound:2007th,Gair:2010iv,Hughes:2021exa}.

That said, how can we identify the last apocenter before plunge? Suppose a particle starts a radial cycle at apocenter $r=r_4$ on an orbit slightly outside the \gls{LSO}. It either plunges or turns at the pericenter and returns to the next apocenter, $r=r_4'$. We can repeat this procedure until the particle plunges and thus identify the last apocenter. However, the orbital parameters drift from their initial values at $r_4$ over successive cycles. This makes it inconvenient to parametrize the \gls{ITP} trajectory by finding the anchor in this way.

We therefore start from the separatrix orbit and work the other way around. We first fix $e$ and $x$, which determine the separatrix $p=p_{\rm sep}(a,e,x)$~\cite{Stein:2019buj}. Then we compute the three separatrix constants $(\mathcal{E}_{\rm sep},\mathcal{L}_z,\mathcal{Q})$. We keep $\mathcal{L}_z$ and $\mathcal{Q}$ fixed and allow a small displacement in energy, $\mathcal{E}=\mathcal{E}_{\rm sep}+\delta\mathcal{E}$, with $\delta\mathcal{E}=\bigO(\mu)$ as defined in Eq.~\eqref{eq:itp_energy_offset}. We place the particle at the apocenter $r_4$ of this geodesic $(\mathcal{E}_{\rm sep}+\delta\mathcal{E},\mathcal{L}_z,\mathcal{Q})$.

The offset $\delta\mathcal{E}$ at the anchor $r=r_4$ can be positive or negative. Its sign distinguishes two scenarios for the separatrix crossing. During the inspiral, we find that $\delta\mathcal{E}<0$ and increases all the way to zero, which may seem counterintuitive as the energy decreases via radiation. The reason is that radiation reaction also changes $\mathcal{L}_z$ and $\mathcal{Q}$, and hence the separatrix energy $\mathcal{E}_{\rm sep}(a,\mathcal{L}_z,\mathcal{Q})$. Taking the variation of $\mathcal{E}_{\rm sep}$ and using $\partial_r R=0$ at the double root $r=r_3=r_2$ gives
\begin{equation}\label{eq:itp_separatrix_energy_variation}
    \begin{aligned}
        \diff\mathcal{E}_{\rm sep}&=\frac{\partial\mathcal{E}_{\rm sep}}{\partial\mathcal{L}_z}\diff\mathcal{L}_z+\frac{\partial\mathcal{E}_{\rm sep}}{\partial\mathcal{Q}}\diff\mathcal{Q}\\
        &=-\left.\frac{\partial R/\partial\mathcal{L}_z}{\partial R/\partial\mathcal{E}}\right|_{r_2}\diff\mathcal{L}_z-\left.\frac{\partial R/\partial\mathcal{Q}}{\partial R/\partial\mathcal{E}}\right|_{r_2}\diff\mathcal{Q}.
    \end{aligned}
\end{equation}
This follows from the double-root condition, as shown in \App~\ref{app:itp_separatrix}.

\begin{figure}[htpb!]
    \centering
    \includegraphics[width=\columnwidth]{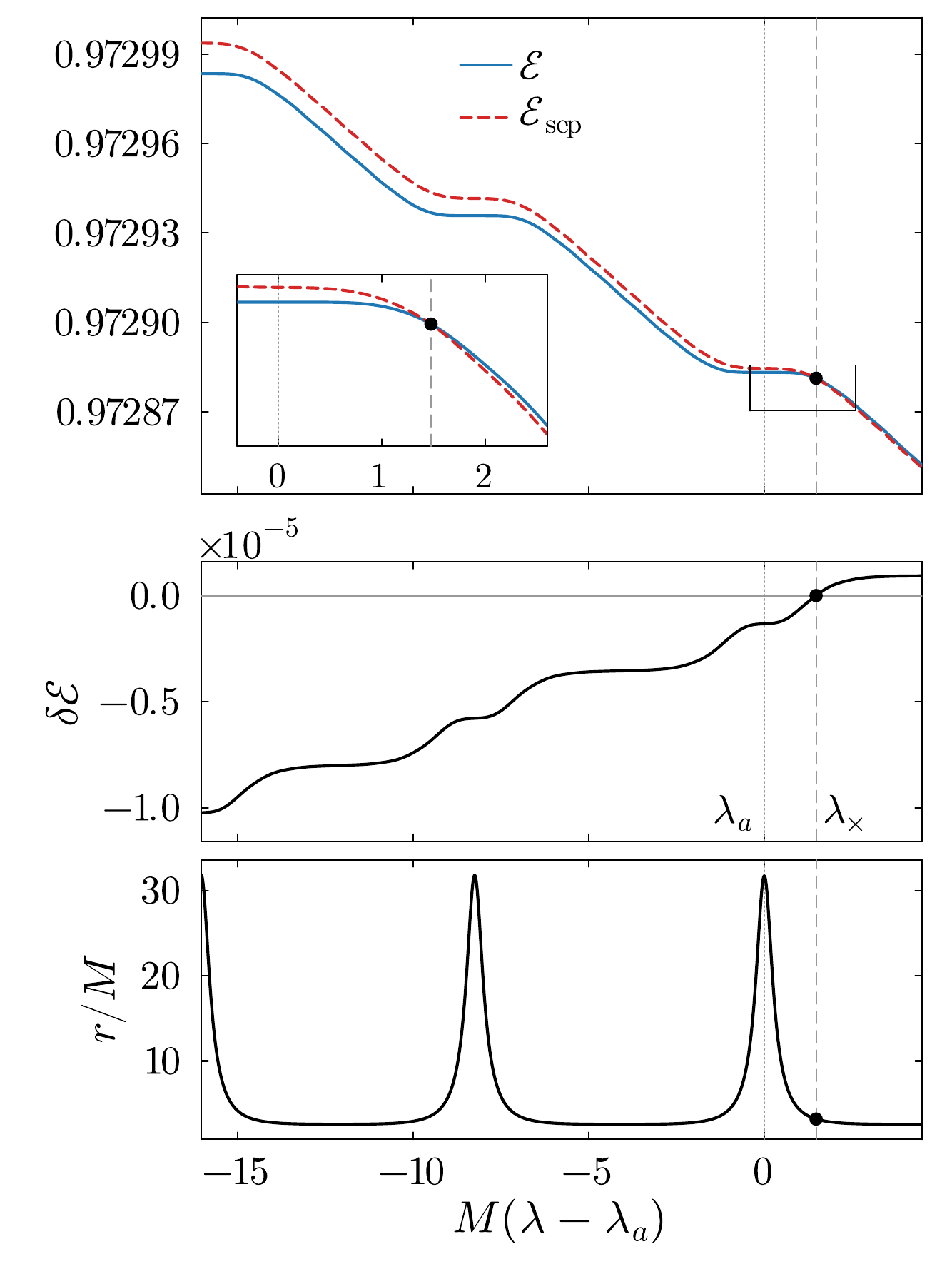}
    \caption{Transition and separatrix crossing for parameters $(a, e, x, \mu, U_a, \chi_a)=(0.9, 0.85, 0.5, 10^{-5}, 0.2, \pi/3)$. The top panel gives the orbital energy $\mathcal{E}$ (solid) and the separatrix energy $\mathcal{E}_{\rm sep}$ (dashed) as a function of $\lambda$ offset by the anchor crossing time $\lambda_a$. The middle panel shows the difference $\delta\mathcal{E}=\mathcal{E}-\mathcal{E}_{\rm sep}$, with $\lambda_{\times}$ denoting the separatrix crossing when $\delta\mathcal{E}=0$. The bottom panel gives the corresponding $r$ coordinate.}
    \label{fig:itp_separatrix_crossing}
\end{figure}

In the equatorial separatrix limit, $\mathcal{Q}=0$ and $\diff\mathcal{E}=\Omega_\varphi(r_2)\diff\mathcal{L}_z$ along the family of unstable circular orbits, where $\Omega_\varphi(r_2)$ is the azimuthal frequency at $r_2$. The particle on the homoclinic orbit whirls as it approaches $r\to r_2=r_3$~\cite{Levin:2008yp}. By Eq.~\eqref{eq:itp_whirl_time}, the whirl timescale $\Delta t_{\rm whirl}$ diverges as $|\delta\mathcal{E}|\to0$. On an eccentric orbit slightly outside the separatrix, the particle radiates energy and angular momentum nearly in the ratio of $\Omega_\varphi(r_2)$ during the whirl. However, it loses less energy per unit angular momentum along the rest of the orbit, where it moves more slowly azimuthally~\cite{OShaughnessy:2002tbu}. Over a complete radial cycle, we find that $\oint_{\rm cyc}\diff\mathcal{E}_{\rm sep}<\oint_{\rm cyc}\diff\mathcal{E}<0$. The orbital energy $\mathcal{E}$ is below $\mathcal{E}_{\rm sep}$, but $\mathcal{E}_{\rm sep}$ falls faster. 

When the two coincide making $\delta\mathcal{E}=0$, the particle crosses the separatrix. We show this process for the same parameters considered in the last section, $(a,e,x,p_{\rm sep})=(0.9,0.85,0.5, 4.761968419910536)$ with $\mu=10^{-5}$. To determine the orbit, we need to first introduce two phases $U_a$ and $\chi_a$. We refer to this set, $(a,e,x,\mu,U_a,\chi_a)=(0.9,0.85,0.5,10^{-5},0.2,\pi/3)$, as the fiducial \gls{ITP} trajectory throughout this paper. We define both phases in the next subsection. Starting from the anchor, we evolve the orbit backward over two radial cycles and forward until the particle enters the plunge. 

The resulting transition is illustrated in Fig.~\ref{fig:itp_separatrix_crossing}. Before the separatrix crossing, both energies decrease, with $\mathcal{E}<\mathcal{E}_{\rm sep}$. The $\mathcal{E}$ follows the rate of $\diff\mathcal{E}/\diff\lambda$ given in Eq.~\eqref{eq:itp_energy_evolution} and $\mathcal{E}_{\rm sep}$ follows the rate in Eq.~\eqref{eq:itp_separatrix_energy_variation} which decays slightly faster than $\mathcal{E}$. The Mino time when the particle reaches the anchor is denoted as $\lambda_a$, and the separatrix crossing time is denoted as $\lambda_\times$. 

The relative position of $\lambda_a$ and $\lambda_\times$ then defines two types of separatrix crossing as follows.
\begin{enumerate}
    \item The \textbf{ingoing crossing} is defined such that $\lambda_a<\lambda_\times$. It occurs when the particle is moving inward from the anchor $r_4$ to $r_3$. 
    \item The \textbf{outgoing crossing} is defined such that $\lambda_a>\lambda_\times$. It occurs when the particle is moving outward from the second-to-last $r_3$ to the anchor $r_4$.
\end{enumerate}

\begin{figure*}[htpb!]
    \centering
    \includegraphics[width=\textwidth]{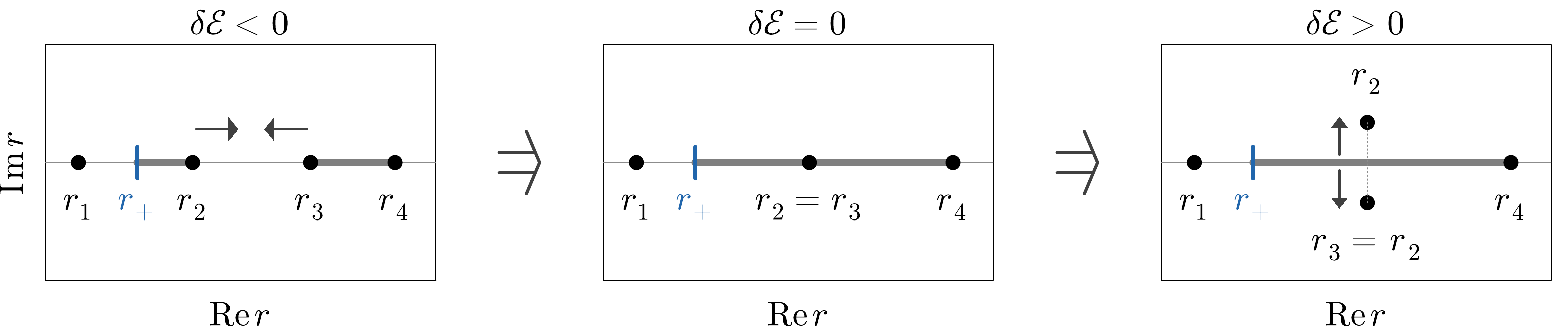}
    \caption{Schematic of the roots of $R(r)=0$ in the complex $r$ plane for $\delta\mathcal{E}<0$ (left), $\delta\mathcal{E}=0$ (middle), and $\delta\mathcal{E}>0$ (right). The roots $r_2$ and $r_3$ approach each other on the real axis, merge into a double root, and then split into a complex conjugate pair. Thick gray segments mark the allowed radial motion, and the blue bar marks the horizon $\rp$.}
    \label{fig:itp_root_structure}
\end{figure*}

A similar classification of the last radial cycle is discussed in Appendix A of Ref.~\cite{Faggioli:2025hff}. Figure~\ref{fig:itp_separatrix_crossing} shows an ingoing crossing. We also notice that $\delta\mathcal{E}$ keeps increasing to positive after the separatrix crossing. A natural question is whether the gap between $r_2$ and $r_3$ can reopen once $\delta\mathcal{E}>0$. For ingoing crossing, the gap disappears at $\delta\mathcal{E}=0$, and the particle passes the former gap after $r_2$ and $r_3$ have merged. However, for outgoing crossing, the particle loses more energy to complete another radial cycle and the double root could split again as the particle approaches the whirl orbit. What happens as $\delta\mathcal{E}>0$ keeps increasing? 

We find that the roots $r_3$ and $r_2$ then leave the real axis as a complex conjugate pair when $\delta\mathcal{E}>0$~\cite{Stein:2019buj,Blanco:2026vcf}. With $r_2=\bar{r}_3$, they eliminate the gap in $r\in[\rp,r_4]$. The particle therefore turns at $r_4$ and plunges directly to $\rp$. When passing the near-whirl orbit $r=\Re\, r_2=\Re\, r_3$, the particle still completes a few azimuthal cycles since $r_2$ and $r_3$ stay within $\bigO(\sqrt{\mu})$ of the real axis. The duration of this passage grows as $\ln(1/\mu)$ [cf.\ Eq.~\eqref{eq:results_whirl_mu}], so the number of these cycles decreases for larger $\mu$. This whirl-like passage is most pronounced at high eccentricity, such as the $e=0.85$ case used for illustration here, and is expected to be less distinct for less eccentric orbits.

Figure~\ref{fig:itp_root_structure} illustrates the migration of the radial roots during the separatrix crossing. For $\delta\mathcal{E}<0$, all four roots are real, $r_1<\rp<r_2<r_3<r_4$, and the radial motion with $R(r)\geq0$ and $r\geq\rp$ is restricted to $[\rp,r_2]\cup[r_3,r_4]$. At $\delta\mathcal{E}=0$, $r_2$ and $r_3$ merge into a double root. For $\delta\mathcal{E}>0$, they form a complex conjugate pair $r_3=\bar{r}_2$, and the allowed region becomes $[\rp,r_4]$.
The two crossing scenarios allow either sign of $\delta\mathcal{E}$ at the anchor. This physical picture offers a natural way to parametrize the transition trajectories.

\subsection{The $(a,e,x,\mu,U_a,\chi_a)$ parametrization of the transition}

To parametrize the transition, we need to find the lower and upper limits of $\delta\mathcal{E}$ by evolving the particle forward and backward from the anchor. Starting from the separatrix orbit with $\delta\mathcal{E}=0$, we decrease the offset to $\delta\mathcal{E}<0$, which lengthens the whirl near pericenter $r_3$. The lower bound $\delta\mathcal{E}_{-}$ is the threshold below which an inner radial turning point appears in the forward evolution. That means if $\mathcal{E}=\mathcal{E}_{\rm sep}+\delta\mathcal{E}$ is too small, the particle returns to the next apocenter again and has not yet reached its last radial cycle.

Increasing $\delta\mathcal{E}$ above zero, on the other hand, moves the pair of roots $r_2$ and $r_3$ farther away from the real axis. The upper bound $\delta\mathcal{E}_{+}$ is the threshold above which the backward evolution has no inner turning point. If $\mathcal{E}=\mathcal{E}_{\rm sep}+\delta\mathcal{E}$ is too large, the orbit does not belong to the \gls{ITP} class. Such motion could arise, for example, if an interaction kicked a smaller black hole toward or away from a \gls{SMBH}, changing its orbital energy by a large fraction, but not from an inspiral followed by a transition to plunge.

We therefore expect $\delta\mathcal{E}_\pm\sim\bigO(\mu)$. Any $\delta\mathcal{E}_a\in(\delta\mathcal{E}_-,\delta\mathcal{E}_+)$ gives an allowed transition orbit whose the last radial cycle includes the anchor $r_a=r(\lambda_a)$. We define the radial phase $U_a$ by
\begin{equation}
    U_a=\frac{\delta\mathcal{E}_a-\delta\mathcal{E}_-}{\delta\mathcal{E}_+-\delta\mathcal{E}_-}\in(0,1).
\end{equation}

\begin{figure*}[htpb!]
    \centering
    \includegraphics[width=\textwidth]{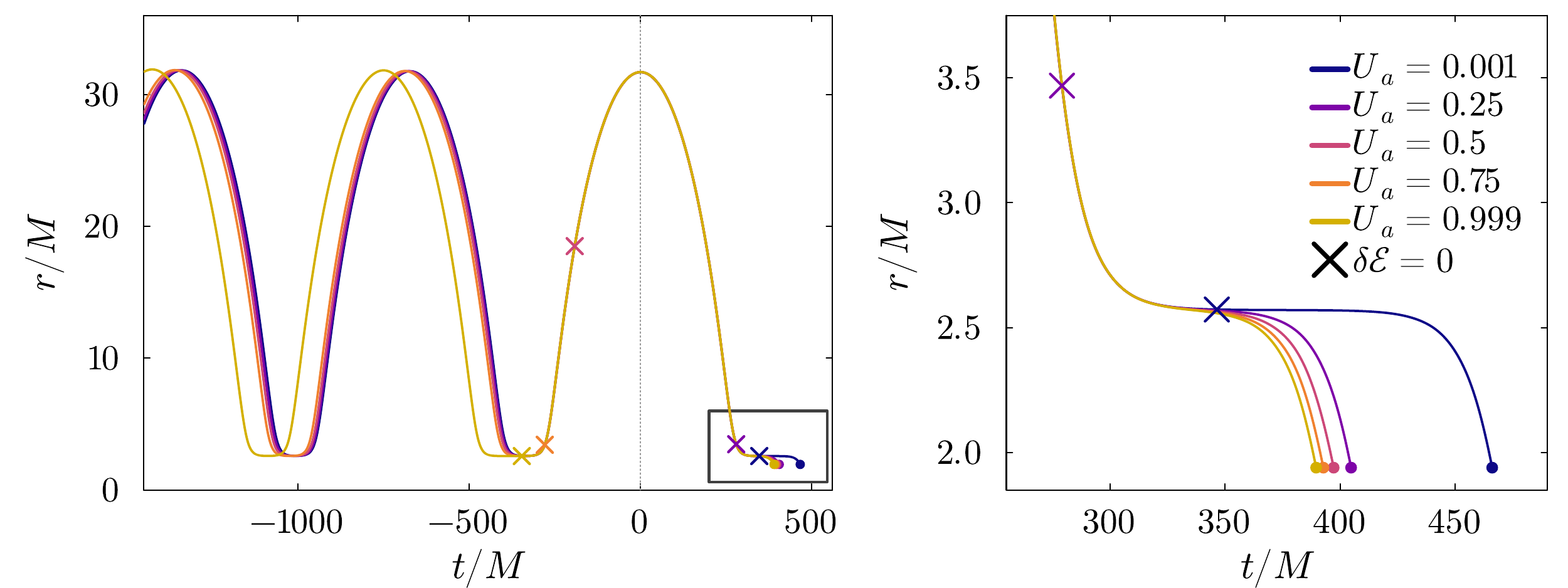}
    \caption{Transition trajectories $r(t)$ for five radial phases $U_a$, aligned at the anchor $t(\lambda_a)=0$. The left panel shows the trajectories from the inspiral to the \gls{LR} (dots). The right panel is the zoom of the final whirl and plunge (black box on the left). Crosses mark the separatrix crossings, $\delta\mathcal{E}=0$.}
    \label{fig:itp_Ua}
\end{figure*}

As an independent parameter, $U_a\in(0,1)$ spans all possible shapes of the last radial cycle. As $U_a\to0$, the particle completes more azimuthal cycles during its final whirl. As $U_a\to1$, it loses more energy during the whirl of the second-to-last radial cycle and plunges more directly on the last cycle. Equation~\eqref{eq:itp_whirl_time} can therefore be reexpressed as
\begin{equation}\label{eq:itp_radial_phase_whirl}
    \Delta t_{\rm whirl}\approx\frac{\Gamma(r_2)}{\sqrt{R''(r_2)/2}}\times
    \begin{cases}\ln(1/U_a) & U_a\to0\\ \ln[1/(1-U_a)] & U_a\to1
    \end{cases}
\end{equation}
where the first and second lines give the whirl timescales of the last and second-to-last radial cycles, respectively.

With the inclination included, the polar motion adds a second phase. Writing $z=\cos^2\theta$, the condition $\Theta(\theta)=0$ in Eq.~\eqref{eq:itp_polar_potential} becomes $a^2(1-\mathcal{E}^2)z^2-bz+\mathcal{Q}=0$, with roots
\begin{equation}\label{eq:itp_polar_roots}
    z_\pm=\frac{b\pm\sqrt{b^2-4a^2(1-\mathcal{E}^2)\mathcal{Q}}}{2a^2(1-\mathcal{E}^2)},
\end{equation}
where $b=\mathcal{Q}+\mathcal{L}_z^2+a^2\left(1-\mathcal{E}^2\right)$.

The particle moves within $0\leq z\leq z_-$. We parametrize the polar motion by $\cos\theta=\sqrt{z_-}\sin\chi$, where $\chi$ satisfies
\begin{equation}\label{eq:itp_polar_phase}
    \frac{\diff\chi}{\diff\lambda}=\sqrt{a^2\left(1-\mathcal{E}^2\right)\left(z_+-z_-\sin^2\chi\right)}.
\end{equation}
The polar phase at the anchor, $\chi_a=\chi(\lambda_a)\in[0,2\pi)$, is the second phase parameter. The values $\chi_a=0,\pi$ denote equatorial crossings and $\chi_a=\pi/2,3\pi/2$ denote polar turning points. On the forced orbit, $z_-$ also evolves, which we discuss in \App~\ref{app:itp_polar}.

Again, we use $(a,e,x,\mu)=(0.9,0.85,0.5,10^{-5})$ as an example. We obtain $\delta\mathcal{E}_{-}=-2.2322\times 10^{-6}$ and $\delta\mathcal{E}_{+}=+2.2965\times 10^{-6}$, therefore $\delta\mathcal{E}_a=0$ corresponds to $U_a=-\delta\mathcal{E}_{-}/(\delta\mathcal{E}_{+}-\delta\mathcal{E}_{-})\approx0.493$. Figure~\ref{fig:itp_Ua} shows the transition trajectories of this set of parameters with a polar phase $\chi_a=\pi/3$, for $U_a=0.001$, $0.25$, $0.5$, $0.75$, and $0.999$, respectively, integrated forward to the \gls{LR} and backward over three apocenters into the inspiral. The two extreme values $U_a=0.001$ and $U_a=0.999$ lie close to the ends of the window, $\delta\mathcal{E}_a\approx\delta\mathcal{E}_\mp$. The smaller $U_a$, the longer the particle whirls near $r_2\approx r_3$ before it plunges, as expected from Eq.~\eqref{eq:itp_radial_phase_whirl}. For $U_a=0.999$, the long whirl instead falls on the second-to-last pericenter passage also as expected. Here we plot the radial motion $r=r(\lambda)$ as a function of $t=t(\lambda)$ where $t(\lambda_a)$ is set to zero and the crosses mark $t=t(\lambda_\times)$. The crosses show that $U_a=0.001$ and $0.25$ give ingoing crossings (so does the $U_a=0.2$ case in Fig.~\ref{fig:itp_separatrix_crossing}) and $U_a=0.5$, $0.75$, and $0.999$ give outgoing crossings.

Here we summarize the method to construct the \gls{ITP} trajectory developed in this section. A particle of mass $\mu$ follows an eccentric, inclined orbit around a \gls{SMBH} of spin $a$. As the system emits \glspl{GW}, the orbital energy $\mathcal{E}$, angular momentum $\mathcal{L}_z$, and Carter constant $\mathcal{Q}$ evolve. The orbit shrinks adiabatically until it gets close to the \gls{LSO}, where we need the detailed radiation profiles instead of the averaged fluxes. Given the eccentricity $e$ and inclination $x$ at the \gls{LSO}, we use $(a,e,x)$ to obtain $(p_{\rm sep},\mathcal{E}_{\rm sep},\mathcal{L}_z,\mathcal{Q})$ and then calculate $\delta\mathcal{E}_\pm$ as described above. At the last apocenter $r(\lambda_a)=r_a$, we specify the radial phase $U_a\in(0,1)$ and the polar phase $\chi_a\in[0,2\pi)$. Thus, each choice of the six parameters $(a,e,x,\mu,U_a,\chi_a)$ fully specifies a transition trajectory. From the anchor, we integrate forward to the plunge and backward into the region of stable adiabatic inspiral.

\section{Waveform calculation using the \gls{SN}-\gls{IBP} formalism}
\label{sec:waveform}

With the \gls{ITP} trajectory constructed in the previous section, we now compute the \gls{GW} waveform it generates. In the \gls{EMRI} limit, the small body can be treated as a point particle moving along this trajectory in the Kerr background. The waveform can then be described by \gls{BHPT}. However, direct numerical evaluation of the standard frequency-domain integral is difficult for a plunging trajectory, for the reasons discussed below. To overcome them, we recently developed the \gls{SN}-\gls{IBP} formalism~\cite{Yin:2025kls}, which computes the waveform precisely and efficiently for trajectories that plunge into the horizon. The waveform calculation therefore reduces to substituting the numerical \gls{ITP} trajectory into this solver. We briefly review the formalism in this section.
Moreover, the tortoise coordinate used in this paper is defined by
\begin{multline}
    \rs=\int^r\frac{\tilde{r}^2+a^2}{\Delta(\tilde{r})}\diff\tilde{r}\\
    =r+\frac{2\rp}{\rp-\rminus}\ln\frac{r-\rp}{2}-\frac{2\rminus}{\rp-\rminus}\ln\frac{r-\rminus}{2}.
\end{multline}

We evaluate the gravitational waveform at infinity. The \gls{GW} contains two physical polarizations $h_+$ and $h_\times$ that are encoded in the asymptotic behavior of the perturbed Weyl scalar as $(\ddot{h}_+-i\ddot{h}_\times)/2=\psi_4(r\to\infty)$. In linear \gls{BHPT}, the Weyl scalar satisfies the Teukolsky equation, which can be solved by separation of variables~\cite{Teukolsky:1973ha}. In particular, in the \gls{BL} coordinates, the waveform at infinity can be written as
\begin{multline}\label{eq:waveform_infinity}
    h(t,r,\theta,\varphi)=h_+-ih_\times\\
    =-\frac{2}{r}\sum_{\ell m}\int_{-\infty}^\infty\diff \omega\frac{Z_{\ell m\omega}^\infty}{\omega^2}{}_{-2}S_{\ell m}^{a\omega}(\theta)e^{-i\omega u+im\varphi},
\end{multline}
where ${}_{-2}S_{\ell m}^{a\omega}(\theta)$ is the \gls{SWSH} function with $s=-2$, $u=t-\rs$ is the retarded time at the observer, and $Z_{\ell m\omega}^{\infty}$ is the frequency-domain mode amplitude, which takes the form of
\begin{equation}\label{eq:Z_infinity}
    Z_{\ell m\omega}^{\infty}=\frac{1}{2i\omega B^{\rm inc}_{\rm T}}\mathcal{I}_{\ell m}(\omega).
\end{equation}
Here, $B_{\rm T}^{\rm inc}$ is the asymptotic incidence amplitude of the radial Teukolsky ``in'' basis $R_{\ell m\omega}^{\rm in}(r)$. The integral $\mathcal{I}_{\ell m}(\omega)$ is obtained by convolving the point-particle source with the radial Teukolsky Green's function~\cite{Sasaki:2003xr,Pound:2021qin}.

For a point-particle source, the integral $\mathcal{I}_{\ell m}(\omega)$ takes the form of
\begin{equation}\label{eq:I_Teukolsky}
    \mathcal{I}_{\ell m}(\omega)=-\int_{\rp}^\infty R_{\ell m\omega}^{\rm in}(\tilde{r})\frac{\mathcal{T}_{\ell m\omega}(\tilde{r})}{\Delta(\tilde{r})^2}\diff\tilde{r},
\end{equation}
where $\mathcal{T}_{\ell m\omega}(r)$ is the source term encoding the particle's trajectory. Its expression is given in \App~\ref{app:kernel}. The overall minus sign arises because the source enters the radial Teukolsky equation~\eqref{eq:teukolsky_radial} as $-\mathcal{T}_{\ell m\omega}$.

Equation~\eqref{eq:I_Teukolsky} has been widely used to model \gls{EMRI} waveforms~\cite{Hughes:2021exa,Katz:2021yft}. It is very efficient because a bound Kerr geodesic is triperiodic, and so is the source term. As a result, its spectrum contains only the discrete frequencies~\cite{Drasco:2005kz}
\begin{equation}\label{eq:bound_mode_frequency}
    \omega_{mnk}=m\Omega_\varphi+n\Omega_r+k\Omega_\theta,
\end{equation}
where $\Omega_{\varphi}$, $\Omega_r$, $\Omega_\theta$ are the azimuthal, radial, and polar frequencies of the bound Kerr geodesic motion with respect to the coordinate time $t$. Therefore, for a bound Kerr geodesic, $Z_{\ell m\omega}^\infty=\sum_{nk}Z_{\ell mnk}^\infty\delta(\omega-\omega_{mnk})$. Each amplitude $Z_{\ell mnk}^\infty$ is given by a Fourier integral over the torus of the radial and polar phases $q_r$ and $q_\theta$ of Eq.~\eqref{eq:itp_torus_average}. It needs the radial and polar motions over only one Mino-time period each, rather than the full orbital history. The waveform at infinity can then be written as a sum over the $(\ell, m, n, k)$ indices as
\begin{equation}\label{eq:bound_waveform_infinity}
    h_+-ih_\times=-\frac{2}{r}\sum_{\ell mnk}\frac{Z_{\ell mnk}^\infty}{\omega_{mnk}^2}S_{\ell mnk}(\theta)e^{-i\omega_{mnk} u+im\varphi},
\end{equation}
where $S_{\ell mnk}(\theta)={}_{-2}S_{\ell m}^{a\omega_{mnk}}(\theta)$.

However, this advantage of Eq.~\eqref{eq:I_Teukolsky} does not carry over to extended sources, such as particles coming from spatial infinity or falling into the \gls{BH}. Because the radial Teukolsky potential is long-ranged, the radial integral diverges if the source extends to infinity for $s=-2$~\cite{Poisson:1996ya,Campanelli:1997sg,Yin:2025kls} or to the horizon for $s=+2$~\cite{Srivastava:2021uku,Lo:2025lpo}.

For a plunge following an inspiral, Eq.~\eqref{eq:I_Teukolsky} still converges for $s=-2$ because the source does not extend to infinity. However, the frequency spectrum is no longer discrete, and the integration in Eq.~\eqref{eq:I_Teukolsky} must cover many orbital cycles up to the horizon crossing. Three numerical difficulties then arise.
\begin{enumerate}
    \item At high frequencies, the integrand in Eq.~\eqref{eq:I_Teukolsky} oscillates rapidly, making numerical integration costly for long trajectories.
    \item As $r\to\rp$, the factors $R_{\ell m\omega}^{\rm in}(r)$, $\mathcal{T}_{\ell m\omega}(r)$, and $1/\Delta^2$ scale differently with $r-\rp$. The final result is finite, but cancellations between large terms can cause a loss of numerical precision.
    \item With $r$ as the integration variable, the phases diverge at the horizon because of redshift and frame dragging. The integrand also diverges at radial turning points.
\end{enumerate}

To address these issues, we combine the \gls{SN} formalism with the \gls{IBP} technique by introducing an auxiliary function $Y_{\ell m\omega}^{\rm in}(r)$ through
\begin{equation}\label{eq:snibp_Y_definition}
    Y_{\ell m\omega}^{\rm in\ \prime\prime}(r)\equiv \frac{X_{\ell m\omega}^{\rm in}[\rs(r)]}{r^2\sqrt{r^2+a^2}}\exp\left(-i\int^r\frac{K}{\Delta}\diff \tilde{r}\right),
\end{equation}
where $X_{\ell m\omega}^{\rm in}$ is the ingoing \gls{SN} solution and $K=(r^2+a^2)\omega-am$. Equation~\eqref{eq:snibp_Y_definition}, as a second-order \gls{ODE}, introduces two degrees of freedom as an additional term $y_0+y_1r$. For plunge trajectories considered here, the source vanishes beyond a finite radius, so the two boundary terms at infinity vanish. We fix $y_0$ and $y_1$ by requiring $Y_{\ell m\omega}^{\rm in}(r\to\rp)=Y_{\ell m\omega}^{\rm in\prime}(r\to\rp)=0$, eliminating the remaining two boundary terms at the horizon produced by \gls{IBP}~\cite{Yin:2025kls}. With this choice, the same auxiliary function is related to the ingoing Teukolsky solution [cf.~Eq.~(35) of Ref.~\cite{Yin:2025kls}] by
\begin{equation}\label{eq:snibp_R_Y}
    R_{\ell m\omega}^{\rm in}(r)=r^2Y_{\ell m\omega}^{\rm in}(r)\exp\left(i\int^r\frac{K}{\Delta}\diff \tilde{r}\right).
\end{equation}

After some algebraic simplification, $\mathcal{I}_{\ell m}(\omega)$ can be written as
\begin{equation}\label{eq:I_SNIBP}
    \mathcal{I}_{\ell m}(\omega)=\int_\gamma \mathcal{K}_{\ell m\omega}(\lambda)e^{i\Phi(\lambda)}\diff \lambda.
\end{equation}
In this integral, the rapid oscillations are isolated in the phase $\Phi=\omega v-m\tilde{\varphi}$, where $v=t+\rs$ and $\tilde{\varphi}=\varphi+\int^r a/\Delta(\tilde{r})\diff\tilde{r}$ are ingoing Kerr coordinates. In the limit of $r\to\rp$, both $v$ and $\tilde{\varphi}$ converge to constants. The kernel function $\mathcal{K}_{\ell m\omega}(\lambda)$ is given by
\begin{multline}\label{eq:snibp_kernel}
    \mathcal{K}_{\ell m\omega}(\lambda)=\mu\left[\mathcal{N}^2(\lambda)\tilde{W}_{nn}(\lambda)\right.\\
    \left.+\mathcal{N}(\lambda)\bar{\mathcal{M}}(\lambda)\tilde{W}_{n\bar{m}}(\lambda)+\bar{\mathcal{M}}^2(\lambda)\tilde{W}_{\bar{m}\bar{m}}(\lambda)\right],
\end{multline}
where
\begin{subequations}\label{eq:velocity_projections}
    \begin{align}
        \mathcal{N} & =u^t-a\sin^2\theta u^\varphi+\frac{\Sigma}{\Delta}u^r,\label{eq:velocity_N}\\
        \bar{\mathcal{M}} & =i a\sin\theta u^t-i\left(r^2+a^2\right)\sin\theta u^\varphi+ \Sigma u^\theta\label{eq:velocity_Mbar}
    \end{align}
\end{subequations}
are the four-velocity projected onto the \gls{NP} tetrad $n_\mu$ and $\bar{m}_\mu$. The expressions of $\tilde{W}_{nn}$, $\tilde{W}_{n\bar{m}}$, and $\tilde{W}_{\bar{m}\bar{m}}$ are derived in \App~\ref{app:kernel}.

The \gls{ITP} trajectory enters Eq.~\eqref{eq:I_SNIBP} through the kernel $\mathcal{K}_{\ell m\omega}(\lambda)$ and the phase $\Phi(\lambda)$. Since the trajectory $\gamma$ is already parametrized by the Mino time $\lambda$, which removes the singularities at the radial turning points, we integrate Eq.~\eqref{eq:I_SNIBP} directly in $\lambda$. At each $\lambda$, the trajectory provides the position $x^\mu(\lambda)$ and the four-velocity $u^\mu=\Sigma^{-1}\diff x^\mu/\diff\lambda$. Together, they give $\mathcal{N}$ and $\bar{\mathcal{M}}$, while the position alone gives $v$ and $\tilde{\varphi}$ in the phase and the point $(r(\lambda),\theta(\lambda))$ at which $\tilde{W}_{nn}$, $\tilde{W}_{n\bar{m}}$, and $\tilde{W}_{\bar{m}\bar{m}}$ are evaluated. These weights are built from $Y_{\ell m\omega}^{\rm in}(r)$, ${}_{-2}S_{\ell m}^{a\omega}(\theta)$, and their first and second derivatives, which depend on the $(\ell, m,\omega)$ mode but not on the trajectory. The integral runs along the whole trajectory, from its start in the adiabatic inspiral to the horizon crossing. Because the kernel remains bounded and numerically stable down to the horizon, $\mathcal{I}_{\ell m}(\omega)$ can be computed with high precision. The waveform then follows from Eqs.~\eqref{eq:Z_infinity} and~\eqref{eq:waveform_infinity} by an inverse \gls{FT}.

\section{Numerical algorithms}
\label{sec:numerics}

The \gls{ITP} trajectory construction and the \gls{SN}-\gls{IBP} formalism of the previous two sections enable us to calculate the waveforms. In this section, we demonstrate the numerical algorithms to construct the \gls{ITP} trajectory, evaluate the convolution~\eqref{eq:I_SNIBP} for a given $(\ell,m,\omega)$, and sample the frequencies adaptively for the inverse \gls{FT} of Eq.~\eqref{eq:waveform_infinity} to get the waveform. Finally, we introduce our new \julia\ package \GenericITP\ with all the algorithms implemented and integrated.

\subsection{Construction of the \gls{ITP} trajectory}
\label{sec:numerics_window}

To evolve the orbit, we integrate the forced Eqs.~\eqref{Eq.4velocities} with Eqs.~\eqref{eq:itp_energy_evolution}--\eqref{eq:itp_lz_evolution}. The averaged fluxes $\langle\diff\mathcal{E}/\diff\lambda\rangle$, $\langle\diff\mathcal{L}_z/\diff\lambda\rangle$, and $\langle\diff\mathcal{Q}/\diff\lambda\rangle$ are obtained as functions of $(p,e,x)$ at fixed $a$, which evolve slowly according to
\begin{equation}\label{eq:numerics_pex_map}
    \frac{\diff}{\diff\lambda}\begin{bmatrix}
        p\\
        e\\
        x
    \end{bmatrix}=\left[\frac{\partial(\mathcal{E},\mathcal{L}_z,\mathcal{Q})}{\partial(p,e,x)}\right]^{-1}\frac{\diff}{\diff\lambda}\begin{bmatrix}
        \mathcal{E}\\
        \mathcal{L}_z\\
        \mathcal{Q}
    \end{bmatrix},
\end{equation}
where the Jacobian $J=\partial(\mathcal{E},\mathcal{L}_z,\mathcal{Q})/\partial(p,e,x)$ is derived analytically by Schmidt~\cite{W_Schmidt_2002} and is inverted numerically in our implementation. As $p\to p_{\rm sep}$, $\det J\propto (p-p_{\rm sep})$, which makes the inverse divergent at the separatrix. The inferred orbital parameters therefore become sensitive to small changes in the constants. This is where the adiabatic approximation breaks down.

We pick a $\delta\mathcal{E}$ and start the evolution from the anchor $r_4$ of $(\mathcal{E}_{\rm sep}+\delta\mathcal{E}, \mathcal{L}_z,\mathcal{Q})$ and set $\lambda_a=0$. Integrating forward, the particle either turns at a pericenter, where $\diff r/\diff\lambda$ changes sign from negative to positive with $\partial_rR>0$, or crosses the \gls{LR} radius $r_{\rm LR}$, which we treat as a signal of plunge. The first outcome means that the anchor is not yet the last apocenter, so it implies $\delta\mathcal{E}<\delta\mathcal{E}_{-}$. Integrating backward, the particle either turns at the previous pericenter, where $\diff r/\diff\lambda$ changes sign with $\partial_rR>0$, or crosses the \gls{LR}. The second outcome means that the backward evolution has no inner turning point, so it implies $\delta\mathcal{E}>\delta\mathcal{E}_{+}$.

Near either threshold the particle whirls near $r_3\approx r_2$ for a long time, but no longer than $\Delta t_{\rm whirl}\sim\bigO(\ln\mu^{-1})$. Every integration therefore ends on one of two events:
\begin{enumerate}
    \item the encounter of an inner turning point,
    \item the crossing of $r_{\rm LR}$.
\end{enumerate}
Both ends of the window $(\delta\mathcal{E}_{-},\delta\mathcal{E}_{+})$ are therefore defined by this binary test about the orbit launched from the anchor.

\begin{algorithm}[t]
\caption{Construction of an \gls{ITP} trajectory}
\label{alg:window}
\KwIn{$(a,e,x,\mu)$ and the phases $(U_a,\chi_a)$}
\KwOut{trajectory $x^\mu(\lambda)$, $u^\mu(\lambda)$ from the inspiral to the horizon}
$(p_{\rm sep},\mathcal{E}_{\rm sep},\mathcal{L}_z,\mathcal{Q})\gets$ separatrix of $(a,e,x)$\;
\textsc{Anchor}$(\delta\mathcal{E})$: apocenter $r_4$ of $(\mathcal{E}_{\rm sep}+\delta\mathcal{E},\mathcal{L}_z,\mathcal{Q})$ with $u^r=0$, $\chi=\chi_a$, $\lambda_a=0$\;
$\delta\mathcal{E}_{\rm cyc}\gets-\delta\mathcal{E}$ at the previous apocenter, integrating \textsc{Anchor}$(0)$ backward over one cycle\;
$\delta\mathcal{E}_-\gets$ bisect on $[-\delta\mathcal{E}_{\rm cyc},0]$, integrating \textsc{Anchor}$(\delta\mathcal{E})$ forward: inner turning point ($\delta\mathcal{E}<\delta\mathcal{E}_-$) or $r_{\rm LR}$ ($\delta\mathcal{E}>\delta\mathcal{E}_-$)\;
$\delta\mathcal{E}_+\gets$ bisect on $[0,\delta\mathcal{E}_{\rm cyc}]$, integrating \textsc{Anchor}$(\delta\mathcal{E})$ backward: inner turning point ($\delta\mathcal{E}<\delta\mathcal{E}_+$) or $r_{\rm LR}$ ($\delta\mathcal{E}>\delta\mathcal{E}_+$)\;
$\delta\mathcal{E}_a\gets\delta\mathcal{E}_-+U_a(\delta\mathcal{E}_+-\delta\mathcal{E}_-)$\;
integrate \textsc{Anchor}$(\delta\mathcal{E}_a)$ forward to $r_{\rm LR}$, then along the plunging geodesic to $\rp$\;
integrate \textsc{Anchor}$(\delta\mathcal{E}_a)$ backward into the adiabatic inspiral\;
\end{algorithm}

The thresholds can be easily found through the bisection illustrated in Algorithm~\ref{alg:window}. The natural scale is the drift of $\delta\mathcal{E}$ over one radial cycle, $\delta\mathcal{E}_{\rm cyc}$, which we obtain by integrating backward one cycle from the anchor with $\delta\mathcal{E}=0$. There should be $\delta\mathcal{E}_-\in(-\delta\mathcal{E}_{\rm cyc}, 0)$ and $\delta\mathcal{E}_+\in(0, \delta\mathcal{E}_{\rm cyc})$. The window width comes out close to one cycle of drift, e.g., $\delta\mathcal{E}_+-\delta\mathcal{E}_-=0.995\,\delta\mathcal{E}_{\rm cyc}$ and $1.015\,\delta\mathcal{E}_{\rm cyc}$ for $(a,e)=(0.9,0.85)$ with $x=1$ and $x=0.5$, as expected from the separatrix crossing picture above. With the anchor energy $\mathcal{E}=\mathcal{E}_{\rm sep}+\delta\mathcal{E}_a$ fixed by $U_a$, the forward leg is integrated to $r_{\rm LR}$, where $\sigma(r)$ in Eqs.~\eqref{eq:itp_energy_evolution} and~\eqref{eq:itp_carter_evolution} has smoothly switched the fluxes off, and continued as a plunging geodesic to the horizon, which is solved using our \KGCode~package.\footnote{\url{https://github.com/CuberYyc808/KerrGeodesics.jl}} The backward leg is integrated through a few apocenters, $3$ by default in our code. The resulting trajectory, sampled in $\lambda$, is the input of the convolution.

\subsection{The convolution integral}
\label{sec:numerics_convolution}

For fixed $(\ell,m,\omega)$, the convolution integral defined in Eq.~\eqref{eq:I_SNIBP} needs the radial function $Y_{\ell m\omega}^{\rm in}(r)$ and its derivatives, together with ${}_{-2}S_{\ell m}^{a\omega}(\theta)$ and its derivatives along the whole trajectory. We obtain $Y_{\ell m\omega}^{\rm in}(r)$ using our \GSNCode~package with the \gls{ISEM} method introduced in \App~\ref{app:isem}. The \gls{ISEM} method reduces the solving timescale of the \gls{GSN} equation to $\sim1$\,ms, which is about $100$ times faster than the previous \texttt{linear} and \texttt{Riccati} methods. This method is also more stable in the $|\omega|\gg 1$, $|a|\to 1$, and large $\ell$ region, where previous methods are ill-behaved. The ${}_{-2}S_{\ell m}^{a\omega}(\theta)$ is solved using our \SWSHCode~package.\footnote{\url{https://github.com/ricokaloklo/SpinWeightedSpheroidalHarmonics.jl}}

The integrand in Eq.~\eqref{eq:I_SNIBP} contains two types of terms.
\begin{enumerate}
    \item mode-dependent: $Y_{\ell m\omega}^{\rm in}$, ${}_{-2}S_{\ell m}^{a\omega}$ and their first and second derivatives,
    \item mode-independent: $r$, $\theta$, $v$, $\tilde{\varphi}$, $\mathcal{N}$, $\bar{\mathcal{M}}$.
\end{enumerate}
Once the \gls{ITP} trajectory is obtained, all the mode-independent quantities ($x^\mu$ and $u^\mu$) are sampled on a grid of nodes $\lambda_k$ and stored for later use. At each node we record $r$, $\theta$, $v$, $\tilde{\varphi}$, $\mathcal{N}$, and $\bar{\mathcal{M}}$. These depend only on the trajectory and are shared by every $(\ell,m,\omega)$ mode. The frequency $\omega$ and $m$ enter the phase only through $\Phi(\lambda_k)=\omega v(\lambda_k)-m\tilde{\varphi}(\lambda_k)$, which is assembled from the stored $v$ and $\tilde{\varphi}$. The mode-dependent quantities still have to be solved for every $(\ell,m,\omega)$. For each mode, we solve for $Y_{\ell m\omega}^{\rm in}$ and ${}_{-2}S_{\ell m}^{a\omega}$ once and evaluate them and their derivatives at the stored $r(\lambda_k)$ and $\theta(\lambda_k)$. This gives $\tilde{W}_{nn}$, $\tilde{W}_{n\bar{m}}$, and $\tilde{W}_{\bar{m}\bar{m}}$, and hence the kernel $\mathcal{K}_{\ell m\omega}$ at every node. A mode therefore costs one \gls{GSN} solve, one \gls{SWSH} solve, and their evaluations on the stored nodes.

We now describe how the nodes $\lambda_k$ are chosen. The integrand is the product of a slowly varying kernel $\mathcal{K}_{\ell m\omega}$ and a rapidly oscillating factor $e^{i\Phi}$, so we divide the trajectory into panels according to the phase. Outside the horizon, each panel carries about $16$ radians of $\Phi=\omega v-m\tilde{\varphi}$ at the highest $|\omega|$ and $|m|$ in use. Near the horizon, the panels are uniform in $\ln(\lambda_{\rm H}-\lambda)$, where $\lambda_{\rm H}$ is the Mino time of the horizon crossing. With the trajectory divided into $P$ panels, $n=24$ \gls{GL} nodes $\lambda_{pk}$ per panel resolve the oscillation, and
\begin{equation}\label{eq:numerics_gl}
    \mathcal{I}_{\ell m}(\omega)\approx\sum_{p=1}^{P}\sum_{k=1}^{n}c_{pk}\,\mathcal{K}_{\ell m\omega}(\lambda_{pk})\,e^{i\Phi(\lambda_{pk})},
\end{equation}
where $c_{pk}$ are the \gls{GL} weights on panel $p$.

As an example, we consider the fiducial \gls{ITP} trajectory $(a,e,x,\mu,U_a,\chi_a)=(0.9,0.85,0.5,10^{-5},0.2,\pi/3)$ and the $(2,2)$ mode, with $|\omega_{\max}|=12$. On a single CPU core, sampling the mode-independent quantities takes $0.4$\,s on $51192$ nodes in $2133$ panels, with $138$ of them near the horizon. Table~\ref{tab:numerics_timing} lists the cost of three frequencies. Solving for $Y_{\ell m\omega}^{\rm in}$ and ${}_{-2}S_{\ell m}^{a\omega}$ and evaluating them at the nodes takes $3$--$5$\,ms. At low frequencies the phase varies slowly, so the \gls{GL} integral needs fewer nodes and takes $\sim1$\,ms. At high frequencies it uses all the nodes and takes $\sim13$\,ms. The last column gives the absolute difference from the result with $n=96$ \gls{GL} nodes per panel.

Finally, we introduce an important but often overlooked setting of the convolution integral~\eqref{eq:I_SNIBP}, a window function that turns the integral on smoothly. The particle evolves from a long adiabatic inspiral, but here we only include the last few cycles and the transition to the plunge. This omits the contribution of the earlier history that should have entered as the initial value of the integral. Turning the integral on abruptly at a manually chosen Mino time $\lambda_{\rm start}$ corresponds to a Heaviside window. To avoid this sharp edge, we multiply the integrand by
\begin{equation}\label{eq:numerics_switch_on}
    \mathcal{W}(\lambda)=\frac{1}{2}\,\mathrm{erfc}\left(-\frac{\lambda-\lambda_{\rm c}}{\Lambda_{\rm w}}\right),
\end{equation}
where $\lambda_{\rm c}$ and $\Lambda_{\rm w}$ are the center and the width of the window. The shape of the window and the length of the turn-on significantly affect the ringdown results, especially the late-time tail, as we discuss in the companion Letters~\cite{CompanionQNM,CompanionTail}.

\begin{table}[t]
\caption{Single-core timings per frequency for the $(2,2)$ mode on the fiducial trajectory.}
\label{tab:numerics_timing}
\begin{ruledtabular}
\begin{tabular}{cccccc}
$\omega$ & $Y$ [ms] & $S$ [ms] & \gls{GL} [ms] & total [ms] & error\\
\hline
$0.001$ & $3.6$ & $0.1$ & $0.8$ & $4.5$ & $9\times10^{-17}$\\
$0.5$ & $2.4$ & $0.2$ & $1.3$ & $3.9$ & $3\times10^{-12}$\\
$5$ & $4.5$ & $0.6$ & $13.4$ & $18.5$ & $2\times10^{-16}$\\
\end{tabular}
\end{ruledtabular}
\end{table}

\subsection{Adaptive frequency sampling and waveform reconstruction}
\label{sec:numerics_sampling}

\begin{figure}[htpb!]
\includegraphics[width=\columnwidth]{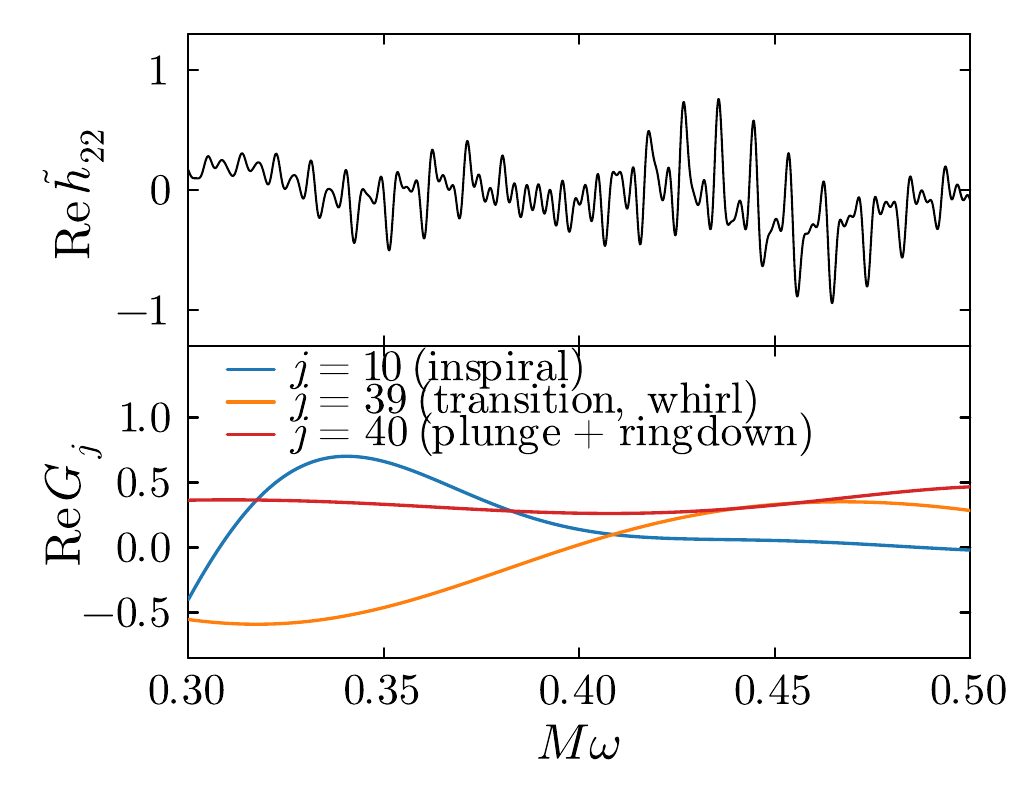}
\caption{Spectrum of the $(2,2)$ mode on the fiducial trajectory before (top) and after (bottom) the \textit{group demodulation}. Each curve is normalized by its maximum.}
\label{fig:numerics_demod}
\end{figure}

As shown in Table~\ref{tab:numerics_timing}, evaluating the convolution integral at a single frequency takes $4$--$20$\,ms. To obtain the waveform, we perform the inverse \gls{FT} defined in Eq.~\eqref{eq:waveform_infinity}. For each $(\ell, m)$ mode, we have
\begin{equation}\label{eq:numerics_H}
\begin{aligned}
    rh_{\ell m}(u)&=\int\diff\omega\,\tilde{h}_{\ell m}(\omega)\,{}_{-2}S_{\ell m}^{a\omega}(\theta)e^{-i\omega u+im\varphi},\\
    \tilde{h}_{\ell m}(\omega)&=-\frac{2Z_{\ell m\omega}^\infty}{\omega^2}.
\end{aligned}
\end{equation}

The number of frequencies needed is determined by the length of the trajectory. Here, we describe the trajectory by the particle's retarded time $u_{\rm p}(\lambda)=t(\lambda)-r_*[r(\lambda)]$ observed at infinity. For the fiducial \gls{ITP} trajectory, $u_{\rm p}$ starts at $u_{\rm p}^{\rm initial}\approx u_{\rm LR}-2386$ and goes to $u^{\rm final}_{\rm p}\to+\infty$, since the distant observer never sees the particle crosses the horizon. The spectrum $\tilde{h}_{\ell m}$ encodes all the details in this range, including the harmonics of $\Omega_r\approx0.0095$ in the inspiral, the whirl near $\Omega_\varphi\approx0.23$, and the ringdown near $\Re\,\omega_{220}^{\rm QNM}\approx0.67$. Therefore, $\tilde{h}_{\ell m}$ oscillates in $\omega$ with a period of $\sim2\pi/2386\approx0.0026$. Resolving it up to $\omega_{\max}=12$ needs $\sim10^5$ frequencies, and the computational cost for this mode is about $1$ CPU hour. A longer trajectory requires denser sampling and thus a higher cost.

To solve this problem, we introduce the \textit{group demodulation} method. We divide the trajectory in $u_{\rm p}$ into segments at nodes $u_1<u_2<\dots<u_{J-1}$ and define the partition by
\begin{equation}\label{eq:numerics_partition}
\begin{aligned}
    &s_j(u_{\rm p})=\vartheta(u_{\rm p}-u_{j-1})-\vartheta(u_{\rm p}-u_j),\\
    &\vartheta(x)=\frac{1}{2}\,\mathrm{erfc}\left(-\frac{x}{T_{\rm s}}\right),
\end{aligned}
\end{equation}
where $u_0=-\infty$, $u_J=+\infty$, and $T_{\rm s}$ is the width of the step. Since $\sum_js_j(u_{\rm p})=\vartheta(+\infty)-\vartheta(-\infty)=1$ holds exactly for every $u_{\rm p}$, we insert it into Eq.~\eqref{eq:numerics_gl} and get
\begin{equation}\label{eq:numerics_gl_j}
    \mathcal{I}_{\ell m}(\omega)\approx\sum_{j,p,k}s_j[u_{\rm p}(\lambda_{pk})]c_{pk}\,\mathcal{K}_{\ell m\omega}(\lambda_{pk})\,e^{i\Phi(\lambda_{pk})}.
\end{equation}
Taking the $j$-summation out, we split the spectrum into $\tilde{h}_{\ell m}=\sum_j\tilde{h}_{\ell m}^{(j)}$. Each segment radiates around a retarded time $\tilde{u}_j\in[u_{j-1},u_j]$, so we demodulate its spectrum by
\begin{equation}\label{eq:numerics_demodulation}
    G_j(\omega)=\tilde{h}_{\ell m}^{(j)}(\omega)e^{-i\omega\tilde{u}_j}.
\end{equation}
The demodulated spectrum $G_j$ varies slowly in $\omega$ compared with $\tilde{h}_{\ell m}$, as shown in Fig.~\ref{fig:numerics_demod} for the fiducial trajectory.

We sample the frequencies with Algorithm~\ref{alg:sampling}. Starting from $|\omega|=0.1$, we march outward to $\omega_{\max}=12$ and inward to $\omega_{\min}=10^{-6}$. All $G_j$ are interpolated with the \gls{CC} method to a relative precision of $10^{-12}$. We initially set $\tilde{u}_j$ to the center of $[u_{j-1},u_j]$ and update it by the group delay $\langle\diff\arg G_j/\diff\omega\rangle$ to remove the mean phase slope over the interval. The waveform can then be written as
\begin{equation}\label{eq:numerics_ift}
    rh_{\ell m}(u)\approx e^{im\varphi}\sum_{j,q} \delta\omega_q\,G_j(\omega_q)\,{}_{-2}S_{\ell m}^{a\omega_q}(\theta)\,e^{-i\omega_q(u-\tilde{u}_j)},
\end{equation}
where $\omega_q$ and $\delta\omega_q$ are \gls{GL} nodes and weights. The $e^{+i\omega_q\tilde{u}_j}$ in the outer phase cancels the \textit{group demodulation} in Eq.~\eqref{eq:numerics_demodulation} exactly.

As an example, we take $T_{\rm s}=8$ for the fiducial trajectory, start the last segment at $u_{\rm LR}-50$, and divide the rest before it into $39$ equal segments, so $J=40$. The $(2,2)$ mode then needs $2102$ frequencies instead of $\sim10^5$ at the same interpolation tolerance. The \textit{group demodulation} method merely redistributes the phase. Its only cost is going from Eq.~\eqref{eq:numerics_gl} to Eq.~\eqref{eq:numerics_gl_j}, i.e., multiplying each node by an extra factor $s_j$, whose cost is negligible compared with evaluating $\mathcal{K}_{\ell m\omega}$. In return, it speeds up the computation by about two orders of magnitude, from about $1$ CPU hour to about $30\,$s on a single core.

\begin{algorithm}[t]
\caption{Adaptive frequency sampling and reconstruction of $h_{\ell m}(u)$}
\label{alg:sampling}
\KwIn{trajectory nodes, partition $\{s_j(u_{\rm p})\}$ with nodes $u_1,\dots,u_{J-1}$, time window $[u_{\rm a},u_{\rm b}]$}
\KwOut{$rh_{\ell m}(u)$ for $u\in[u_{\rm a},u_{\rm b}]$}
\ForEach{march: $\omega\gtrless0$, from $|\omega|=0.1$ outward to $\omega_{\max}$ and inward toward $\omega_{\min}$}{
  $\tilde{u}_j\gets$ center of $[u_{j-1},u_j]$, with $u_0\to u_{\rm p}^{\rm initial}$ and $u_J\to u_{\rm LR}$\;
  \ForEach{frequency interval of the march}{
    interpolate every $G_j$ with the \gls{CC} method to precision $10^{-12}$\;
    $\tilde{u}_j\gets\tilde{u}_j+\langle\diff\arg G_j/\diff\omega\rangle$\;
  }
}
complete $\tilde{h}_{\ell m}$ below $\omega_{\min}$ by the low-frequency power law\;
evaluate Eq.~\eqref{eq:numerics_ift}\;
\end{algorithm}

\subsection{The \GenericITP\ package}
\label{sec:numerics_package}

\begin{table*}[htpb!]
\caption{Grid of the separatrix flux table. The nodes in $a$ and $e$ are Chebyshev--Lobatto nodes in the listed coordinate. The nodes in $x$ are Radau nodes $x_k=[1+\cos(2k\pi/(2n-1))]/2$ on each side of the equatorial plane, and those in $d$ include $d=0$.}
\label{tab:numerics_flux_grid}
\begin{ruledtabular}
\begin{tabular}{llll}
 & range & coordinate & nodes\\
\hline
$d$ & $0\le d\le1$ & $1/[\ln(1/d)+5]$ & 14\\
$e$ & $0\le e\le0.9$ & $\sqrt{e}$ & 13\\
$a$ (prograde) & $0\le a\le0.99$ & $-\ln(1-a)$ & 13\\
$a$ (retrograde) & $0\le a\le0.99$ & $\sqrt{1-a}$ & 10\\
$|x|$ & $0<|x|\le1$ & $|x|$ & $7\ (a<0.6)$ \& $12\ (a\ge0.6)$\\
\end{tabular}
\end{ruledtabular}
\end{table*}

Here we introduce a new \julia\ package, \GenericITP, that constructs the \gls{ITP} trajectories and computes their waveforms with the \gls{SN}-\gls{IBP} formalism. With the numerical algorithms of Secs.~\ref{sec:numerics_window}--\ref{sec:numerics_sampling}, a trajectory with $(a,e,x,\mu,U_a,\chi_a)$ is constructed in $\sim0.1\,$s and an $(\ell,m)$ mode waveform is obtained in $\sim30\,$s on a single CPU core.

However, this estimate leaves out the most time-consuming part of the calculation, the averaged fluxes in Eq.~\eqref{eq:itp_energy_balance}. Obtaining the six fluxes $\langle\dot{\mathcal{E}}\rangle^{\infty}$, $\langle\dot{\mathcal{E}}\rangle^{\rm H}$, $\langle\dot{\mathcal{L}}_z\rangle^{\infty}$, $\langle\dot{\mathcal{L}}_z\rangle^{\rm H}$, $\langle\dot{\mathcal{Q}}\rangle^{\infty}$, and $\langle\dot{\mathcal{Q}}\rangle^{\rm H}$ to a relative precision of $10^{-8}$ typically requires summing millions of $(\ell,m,n,k)$ modes, including modes up to $\ell\sim100$ because the orbit is close to the separatrix and up to $n\sim1000$ at high eccentricity. For a single orbit, this takes several hours on one CPU core using \GSNCode. Since the orbit evolves continuously, the averaged fluxes must be updated at every step and fed into Eq.~\eqref{eq:numerics_pex_map} to update the orbit.

We therefore precompute the fluxes on a fixed near-separatrix grid and interpolate between the grid points. The grid is four-dimensional in $(a,e,x,d)$, where $d=p-p_{\rm sep}(a,e,x)$. In each radial cycle the particle whirls near $r_2$ for a time $\propto\ln(1/d)$ [cf.\ Eq.~\eqref{eq:itp_whirl_time}], radiating at the rate $F_{\rm u}$ of the unstable spherical orbit at $r_2$, so that near the separatrix
\begin{equation}\label{eq:numerics_sep_law}
    F\approx F_{\rm u}-\frac{f}{\ln(1/d)+g}
\end{equation}
with $f$ and $g$ regular at $d=0$. We use $1/[\ln(1/d)+5]$ as the coordinate in $d$, with $F_{\rm u}$ as the node at $d=0$, and set $F=F_{\rm u}$ for $d\le0$, where the osculating orbit is no longer bound. Table~\ref{tab:numerics_flux_grid} lists the nodes in all four directions. A query interpolates successively in $x$, $a$, $e$, and $d$ with one-dimensional polynomial interpolation.

The table contains about $4\times10^4$ grid points computed with \texttt{Teukolsky\_pointparticle\_flux} of \GSNCode, with a tolerance of $10^{-8}$ for $e\le0.4$ and $10^{-6}$ otherwise, at a cost of about $8\times10^4$ CPU hours. At $400$ random test off-grid points, the interpolated energy flux has a median relative error of $2\times10^{-5}$.

The fiducial trajectory and its $(2,2)$ and $(3,3)$ mode waveforms, for example, can be obtained by
{\small
\begin{verbatim}
using GenericITP
T = itp_trajectory(0.9, 0.85, 0.5, 1e-5,
        0.2, pi/3; n_back = 3)
wf = itp_waveform(T; modes = [(2, 2), (3, 3)],
        obs = (pi/6, 0))
\end{verbatim}
}
\noindent The six arguments of \texttt{itp\_trajectory} are $(a,e,x,\mu,U_a,\chi_a)$, respectively, and \texttt{n\_back} (default $3$) is the number of apocenters traversed in the backward integration from the anchor. The \texttt{modes} lists the $(\ell,m)$ modes and \texttt{obs} the observer direction $(\theta_{\rm obs},\varphi_{\rm obs})$ (default $(\pi/2,0)$). The output \texttt{wf.u} is the retarded time series $u$, \texttt{wf.hmodes[k]} the $k$th requested mode $rh_{\ell m}(u)/\mu$ of Eq.~\eqref{eq:numerics_H}, and \texttt{wf.h} their sum $r(h_+-ih_\times)/\mu$.

\section{Results}
\label{sec:results}

In this section, we show the waveforms computed with \GenericITP. We first look into the fiducial trajectory defined in Sec.~\ref{sec:itp_anchor}, $(a,e,x,\mu,U_a,\chi_a)=(0.9,0.85,0.5,10^{-5},0.2,\pi/3)$. We then vary the phases $(U_a,\chi_a)$, the orbital parameters $(e,x)$, the spin $a$, and the mass ratio $\mu$ to see how the waveform changes. All trajectories are extended backward over three apocenters before the anchor.

The waveforms are observed in the direction $(\theta_{\rm obs},\varphi_{\rm obs})=(\pi/6,0)$. They are plotted against the retarded time $u$ relative to the \gls{LR} crossing time $u_{\rm LR}$. Similarly, $u_\times$ denotes the retarded time of the separatrix crossing $\lambda_\times$, where $\delta\mathcal{E}=0$.

\begin{figure}[htbp!]
    \centering
    \includegraphics[width=\columnwidth]{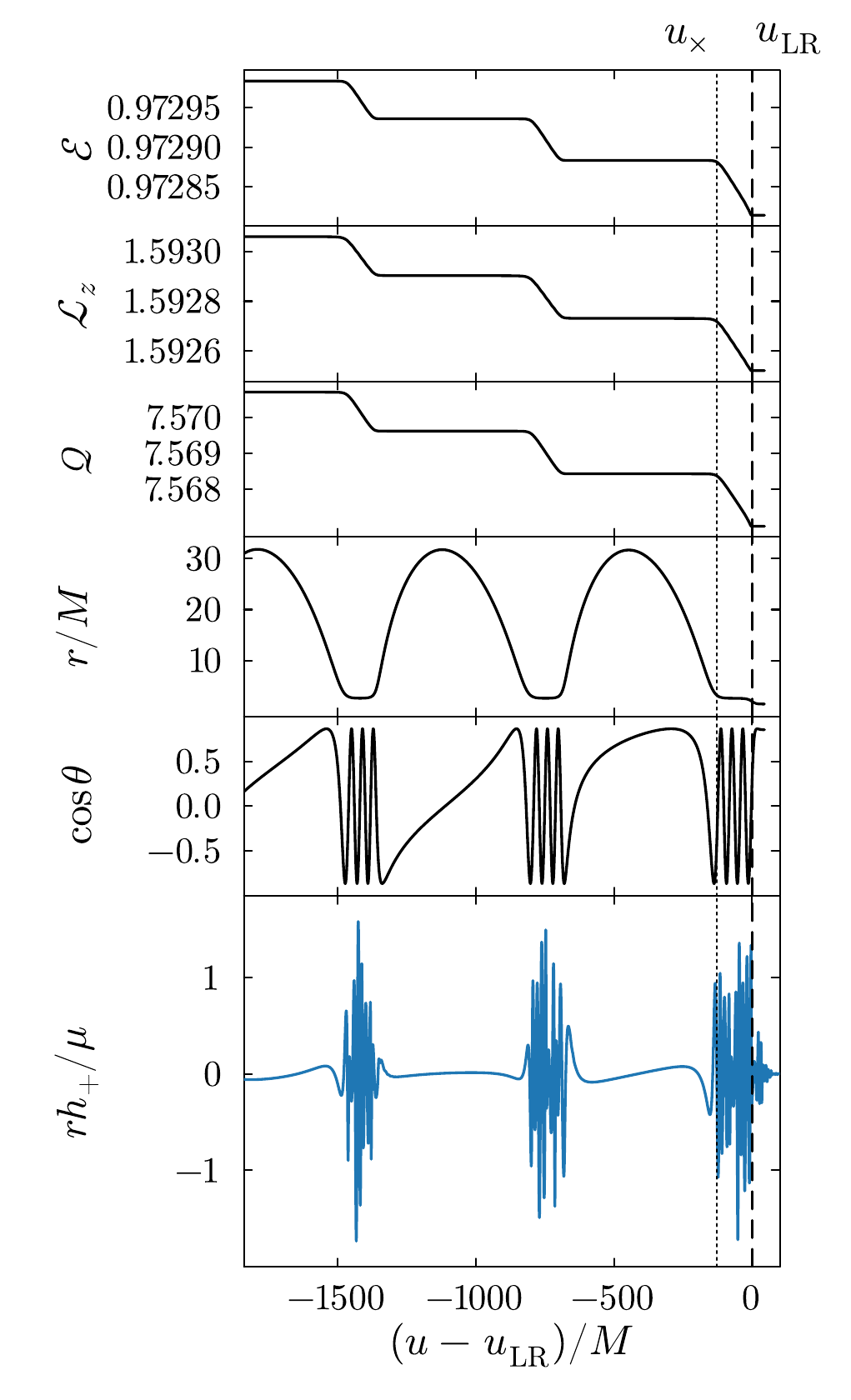}
    \caption{The fiducial \gls{ITP} trajectory and waveform against the retarded time. From top to bottom, the panels show $\mathcal{E}$, $\mathcal{L}_z$, $\mathcal{Q}$, $r$, $\cos\theta$, and the waveform $rh_+/\mu$ summed over all $437$ modes with $\ell\le20$. The dotted and dashed lines mark the separatrix crossing $u_\times$ and the \gls{LR} crossing $u_{\rm LR}$.}
    \label{fig:fiducial_anatomy}
\end{figure}

\begin{figure*}[tbp]
    \centering
    \includegraphics[width=\textwidth]{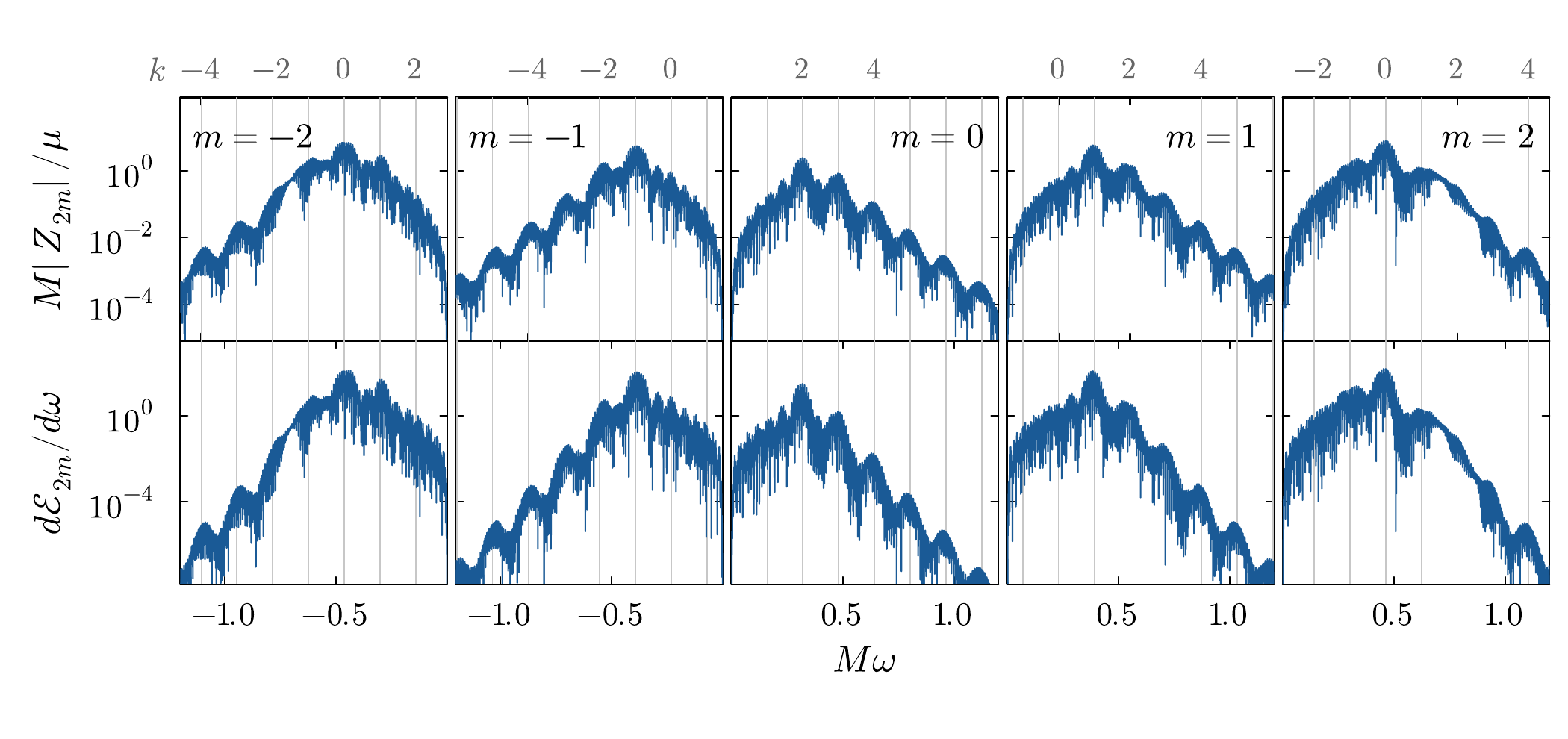}
    \caption{Amplitude spectra $|Z_{2m}(\omega)|$ (top) and energy spectra $\diff\mathcal{E}_{2m}/\diff\omega$ (bottom) of the five $\ell=2$ modes of the fiducial waveform. The gray vertical lines mark the whirl harmonics $\omega_{mk}$ of Eq.~\eqref{eq:results_whirl_harmonics}, labeled by $k$ on the top axis.}
    \label{fig:whirl_spectra}
\end{figure*}

\begin{figure}[htbp!]
    \centering
    \includegraphics[width=\columnwidth]{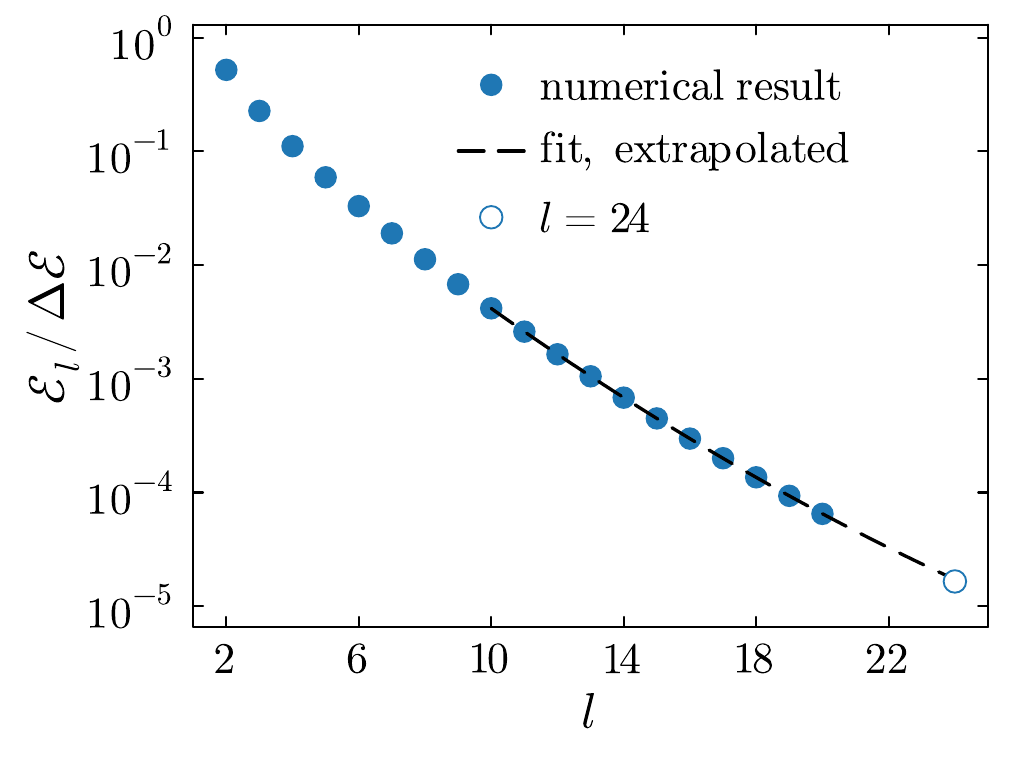}
    \caption{Radiated energy $\mathcal{E}_\ell$ normalized by $\Delta\mathcal{E}$ for the fiducial waveform (filled circles). The dashed line is the quadratic fit of $\ln(\mathcal{E}_\ell/\Delta\mathcal{E})$ over $10\le\ell\le20$, extrapolated to $\ell=24$. The open circle is the computed value at $\ell=24$.}
    \label{fig:mode_energy}
\end{figure}

\begin{figure*}[htbp!]
    \centering
    \includegraphics[width=\textwidth]{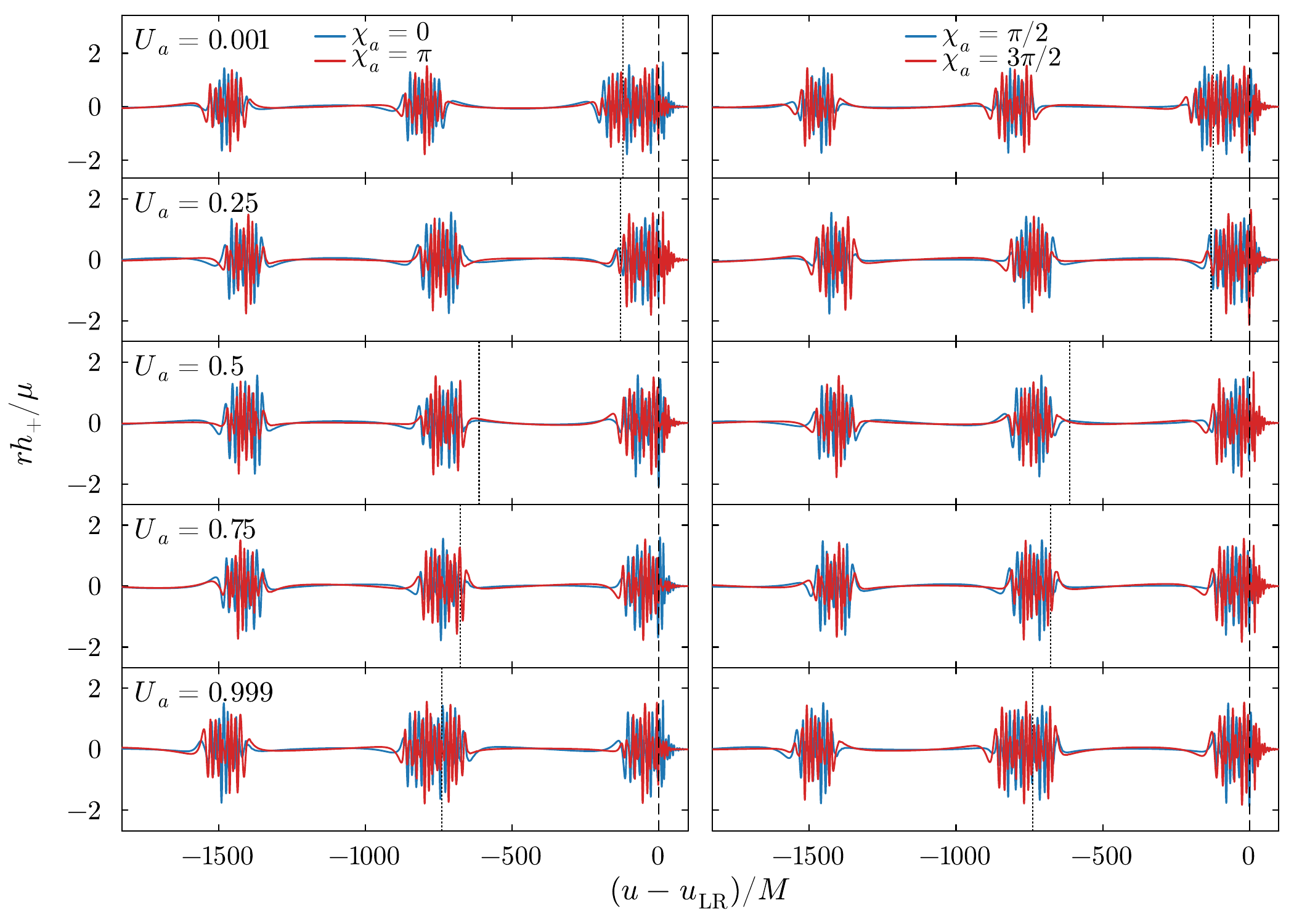}
    \caption{Waveforms $rh_+/\mu$ for the anchor phases $U_a=0.001$, $0.25$, $0.5$, $0.75$, and $0.999$ (rows from top to bottom), with $\chi_a=0$ and $\pi$ in the left column and $\chi_a=\pi/2$ and $3\pi/2$ in the right column. The dotted and dashed lines mark $u_\times$ and $u_{\rm LR}$.}
    \label{fig:phase_grid}
\end{figure*}

\begin{figure*}[tbp]
    \centering
    \includegraphics[width=\textwidth]{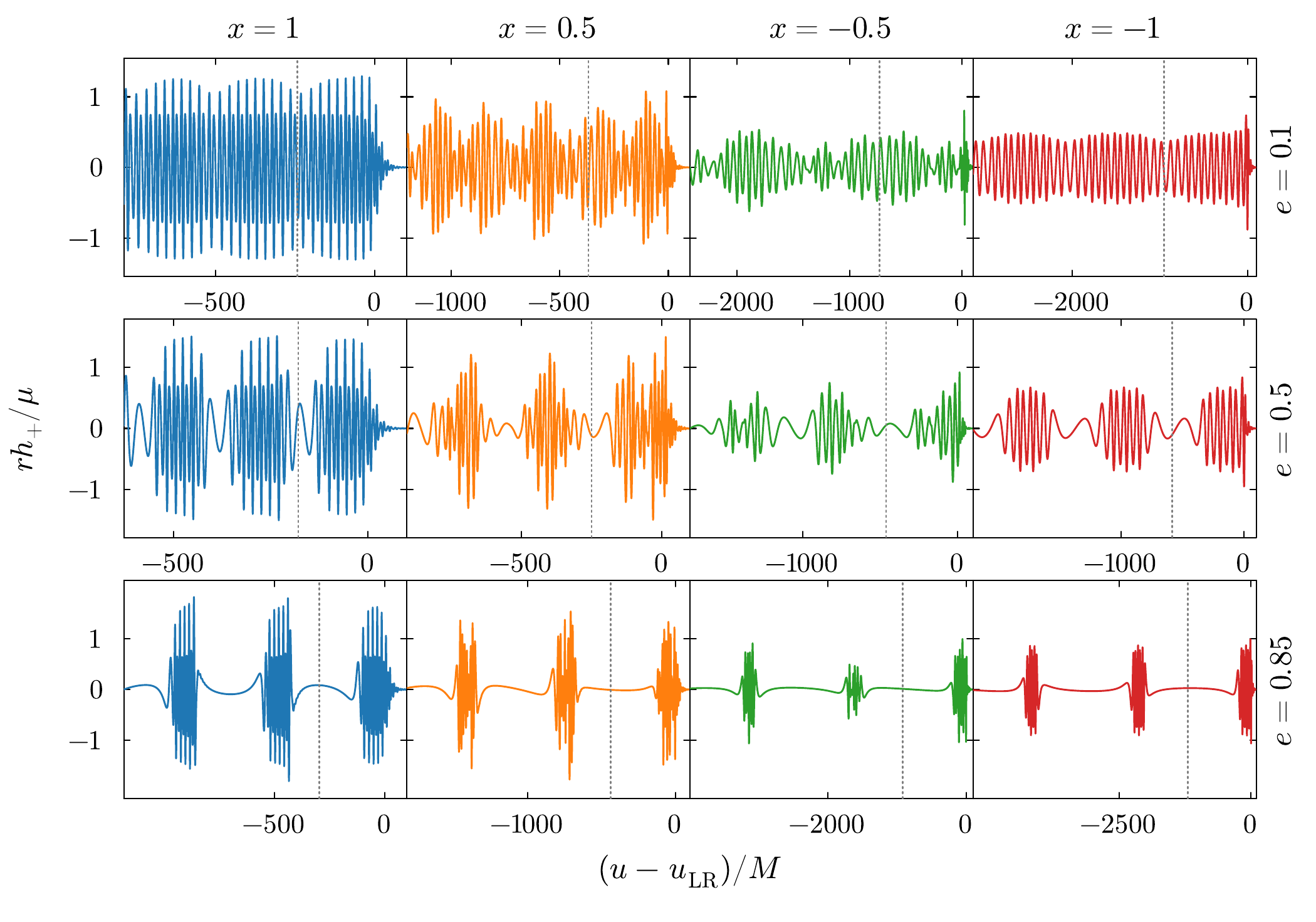}
    \caption{Waveforms $rh_+/\mu$ for $e=0.1$, $0.5$, and $0.85$ (rows from top to bottom) and $x=1$, $0.5$, $-0.5$, and $-1$ (columns from left to right). The dotted line marks the anchor.}
    \label{fig:waveform_shapes}
\end{figure*}

\begin{figure*}[tbp]
    \centering
    \includegraphics[width=\textwidth]{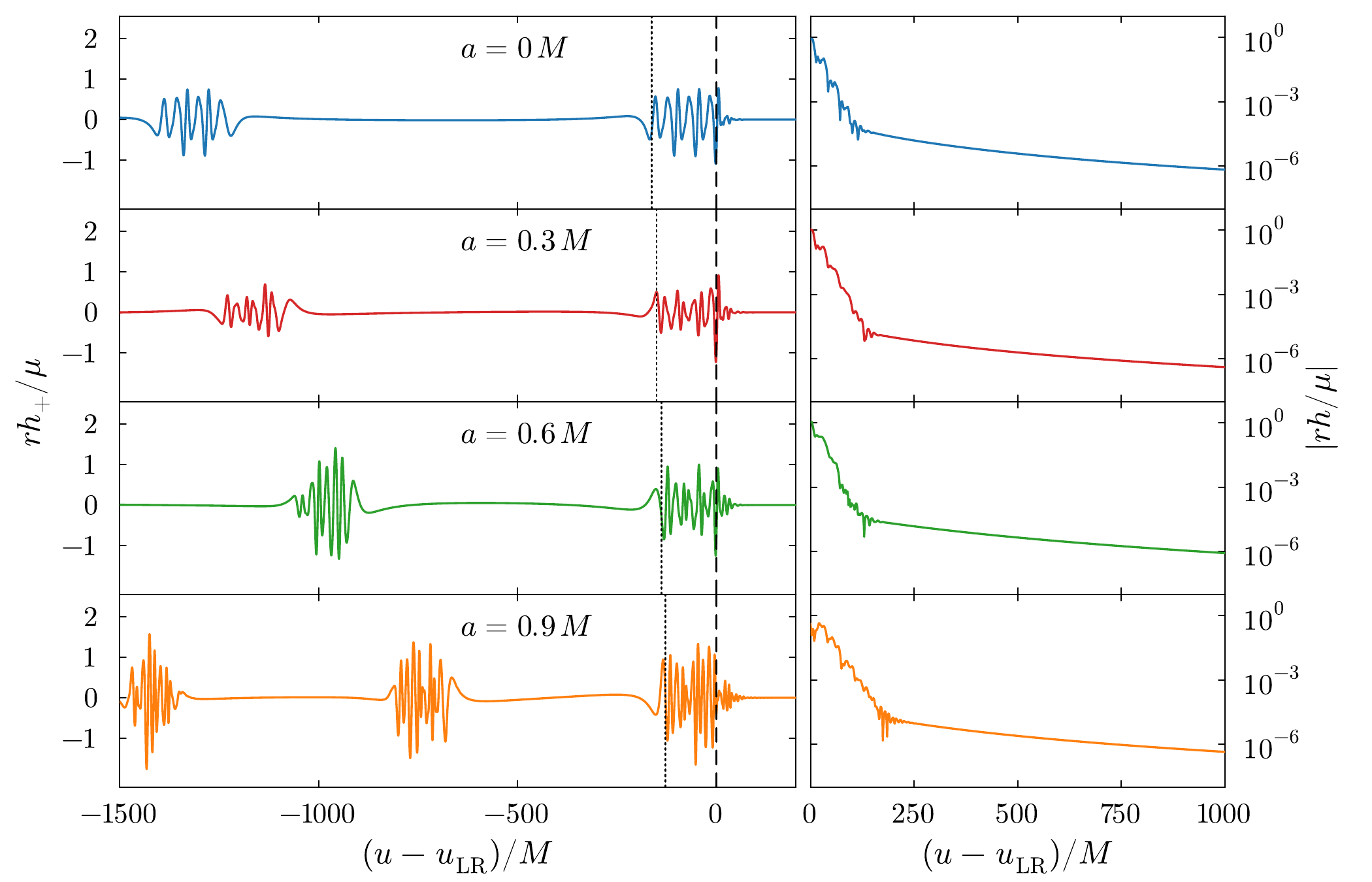}
    \caption{Waveforms for $a=0$, $0.3$, $0.6$, and $0.9$ (rows from top to bottom), with the other parameters of the fiducial trajectory. The left panels show $rh_+/\mu$ with $u_\times$ (dotted) and $u_{\rm LR}$ (dashed), and the right panels show $|rh/\mu|$ after the \gls{LR} crossing on a logarithmic scale.}
    \label{fig:spin_waveforms}
\end{figure*}

\begin{figure*}[tbp]
    \centering
    \includegraphics[width=\textwidth]{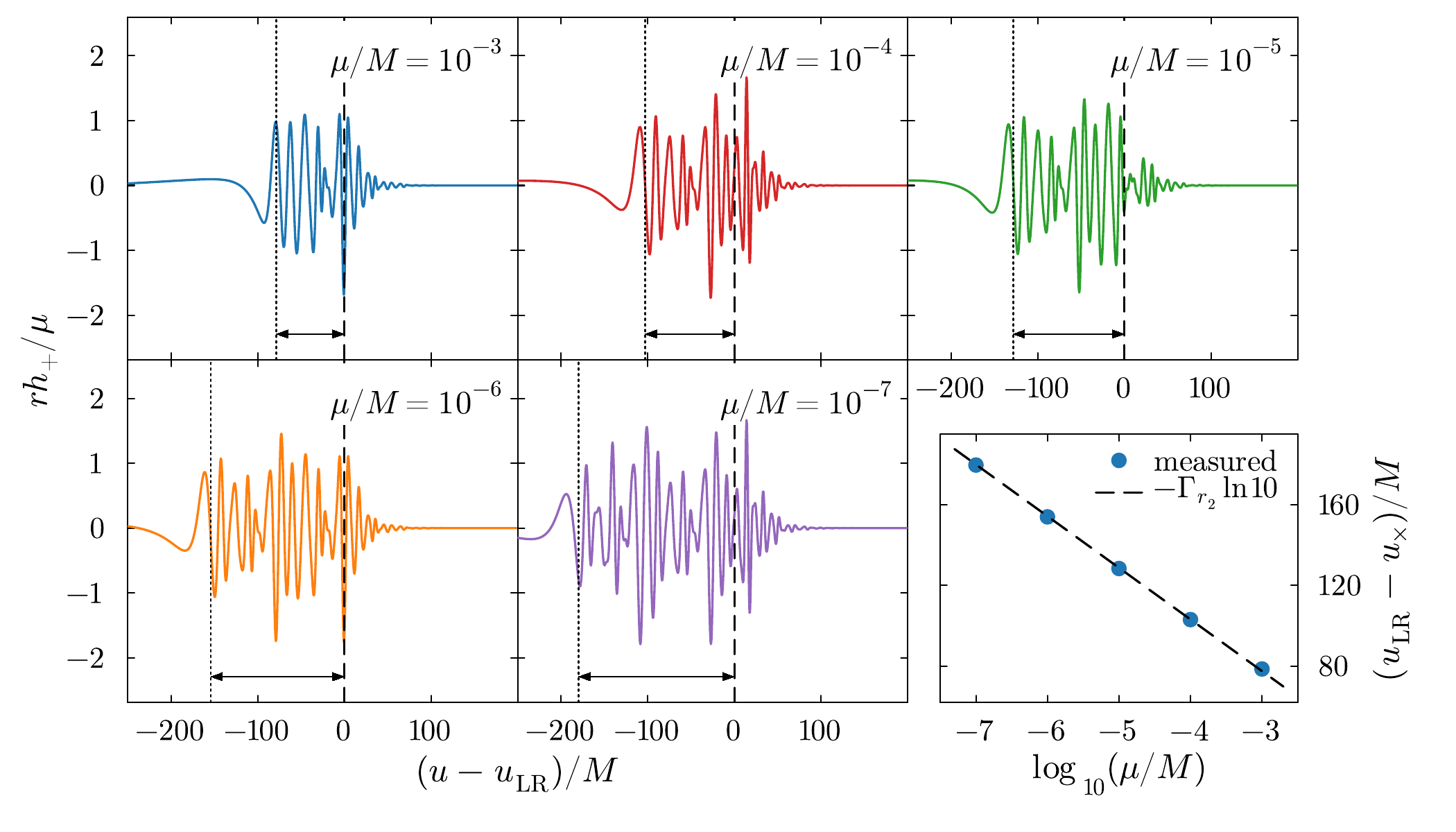}
    \caption{Waveforms $rh_+/\mu$ of the fiducial trajectory with $\mu=10^{-3}$, $10^{-4}$, $10^{-5}$, $10^{-6}$, and $10^{-7}$, with $u_\times$ (dotted) and $u_{\rm LR}$ (dashed). The bottom right panel shows the duration $u_{\rm LR}-u_\times$ against $\log_{10}\mu$ (circles) and the prediction of Eq.~\eqref{eq:results_whirl_mu} with the slope $-\Gamma_{r_2}\ln10$ (dashed).}
    \label{fig:mass_ratio}
\end{figure*}

\subsection{The fiducial waveform}
\label{sec:results_fiducial}

Figure~\ref{fig:fiducial_anatomy} shows the fiducial trajectory and its waveform over the last two radial cycles of the inspiral, the transition, and the plunge. The upper three panels show the evolution of the constants of motion, which do not decrease at a uniform rate. Near the apocenter $r_4\approx32$, the particle radiates little. The constants $\mathcal{E}$, $\mathcal{L}_z$, and $\mathcal{Q}$ stay almost unchanged there over a time span of several hundred. Near the pericenter, the particle whirls at $r\approx r_2\approx2.6$ while its polar angle oscillates several times, as shown in the $\cos\theta$ panel. During each whirl, $\mathcal{E}$ drops by about $5\times10^{-5}$ within about $150$ in the retarded time. The constants therefore change in steps, one step per radial cycle, as expected from the radiation profile in Fig.~\ref{fig:itp_radiation_profile}. On the last whirl, the particle crosses the separatrix at $u_\times-u_{\rm LR}=-128.4$. As shown in Fig.~\ref{fig:itp_Ua}, this is an ingoing crossing, so the particle plunges without returning to the apocenter.

The waveform in the bottom panel is summed over all $437$ modes with $2\le\ell\le20$. It consists of bursts emitted during the whirls. Between two bursts, the particle passes through the apocenter and only a slow modulation is visible. The fast oscillations within a burst follow the azimuthal and polar motion near $r_2$. The last burst extends through $u_{\rm LR}$ and turns into the ringdown. The separatrix crossing at $u_\times$ is marked by the dotted line.

Since the \gls{ITP} trajectory is not periodic, the spectrum of each mode is continuous rather than the discrete set in Eq.~\eqref{eq:bound_mode_frequency}. The energy flux at infinity is $\diff E/\diff u=\lim_{r\to\infty}(r^2/16\pi)\oint|\partial_uh|^2\diff\Omega$.
We substitute Eq.~\eqref{eq:waveform_infinity} into it and use Parseval's theorem with the \gls{SWSH} normalization $2\pi\int_0^\pi|{}_{-2}S_{\ell m}^{a\omega}|^2\sin\theta\,\diff\theta=1$. The energy radiated in the $(\ell,m)$ mode is then $\int_{-\infty}^{\infty}\diff\omega\,\diff\mathcal{E}_{\ell m}/\diff\omega$, with the energy spectrum
\begin{equation}\label{eq:results_energy_spectrum}
    \frac{\diff\mathcal{E}_{\ell m}}{\diff\omega}=\frac{\left|Z_{\ell m\omega}^\infty\right|^2}{2\mu^2\omega^2},
\end{equation}
where the radiated energy $\mathcal{E}_{\ell m}$ is in units of $\mu^2$.

Figure~\ref{fig:whirl_spectra} shows $|Z_{2m}(\omega)|$ and $\diff\mathcal{E}_{2m}/\diff\omega$ for the five $\ell=2$ modes. For $m=1,2$ we show the positive-frequency part, $0\le \omega\le1.2$. For $m=-1,-2$ we show the negative-frequency part, $-1.2\le \omega\le0$. With the time dependence $e^{-i\omega u+im\varphi}$ in Eq.~\eqref{eq:waveform_infinity}, a mode with $\omega/m>0$ describes a pattern rotating in the $+\varphi$ direction. The fiducial orbit is prograde. During the whirls, where most of the energy is radiated, the particle moves in the $+\varphi$ direction with $\diff\varphi/\diff t\approx\Omega_\varphi^{\rm w}>0$. For $m\neq0$, the radiation in each mode therefore concentrates at frequencies with the same sign as $m$. In the fiducial waveform, the positive-frequency part carries more than $98\%$ of the energy of the $m=1$ mode and $99.97\%$ of the $m=2$ mode. The same holds for the negative-frequency part of the $m=-1,-2$ modes. The $m=0$ spectrum is symmetric in $\omega$, so we show only $\omega>0$ for $m=0$. Over the plotted range, the energy spectra fall by six orders of magnitude.

On top of the broad hump there is a series of small peaks, which come from the whirls. As $p\to p_{\rm sep}$, the radial period diverges and $\Omega_r\to0$. The particle on the homoclinic orbit then spends most of its time near the unstable spherical orbit at $r_2\approx r_3$. The other two frequencies approach those of this spherical orbit, $\Omega_\varphi^{\rm w}$ and $\Omega_\theta^{\rm w}$. Equation~\eqref{eq:bound_mode_frequency} then reduces to the whirl harmonics
\begin{equation}\label{eq:results_whirl_harmonics}
    \omega_{mk}=m\Omega_\varphi^{\rm w}+k\Omega_\theta^{\rm w}.
\end{equation}
For the separatrix orbit with $(a,e,x)=(0.9,0.85,0.5)$, we have $r_2=2.570$, $\Omega_\varphi^{\rm w}=0.2318$, and $\Omega_\theta^{\rm w}=0.1607$. The peaks in Fig.~\ref{fig:whirl_spectra} lie near the whirl harmonics $\omega_{mk}$ with integer $k$. The strongest peak of each mode is near $k=0$, e.g., $\omega_{20}=0.464$. The spectrum therefore carries the signature of the whirl orbit, where most of the energy is radiated.

Then we check how many $\ell$ modes we need to get a convergent waveform. From Eq.~\eqref{eq:results_energy_spectrum}, the energy radiated to infinity in each $\ell$ is
\begin{equation}\label{eq:results_mode_energy}
    \mathcal{E}_\ell=\sum_{m=-\ell}^{\ell}\mathcal{E}_{\ell m}=\sum_{m=-\ell}^{\ell}\int_{-\infty}^{\infty}\frac{\diff\mathcal{E}_{\ell m}}{\diff\omega}\diff\omega.
\end{equation}
Figure~\ref{fig:mode_energy} shows $\mathcal{E}_\ell$ normalized by the total energy loss $\Delta\mathcal{E}=\sum_{\ell\le20}\mathcal{E}_\ell$. The $\ell=2$ modes carry $52\%$ of the energy. The $\ell=3$ and $\ell=4$ modes carry $23\%$ and $11\%$, respectively. Beyond that, $\mathcal{E}_\ell$ decays almost exponentially. We fit $\ln(\mathcal{E}_\ell/\Delta\mathcal{E})$ over $10\le\ell\le20$ with a quadratic polynomial in $\ell$. Its extrapolation to $\ell=24$ predicts $1.72\times10^{-5}$. We then compute all $49$ modes with $\ell=24$ and obtain $1.65\times10^{-5}$, within $4\%$ of the prediction. Summing the fit over $\ell>20$ gives about $2\times10^{-4}$ of the total. The waveform with $\ell\le20$ in Fig.~\ref{fig:fiducial_anatomy} thus misses only this small fraction of the radiated energy.

Truncating at $\ell\le4$ captures $86\%$ of the energy in the fiducial case. In the next subsection, we scan the other parameters and compute waveforms that include all the $21$ modes with $\ell\le 4$. This truncation captures the main features of the waveforms.

\subsection{Dependence on the parameters}
\label{sec:results_scan}

We first vary the two anchor phases, $U_a$ and $\chi_a$. Figure~\ref{fig:phase_grid} shows the waveforms of $(a,e,x,\mu)=(0.9,0.85,0.5,10^{-5})$ for the same five values of $U_a$ as in Fig.~\ref{fig:itp_Ua} and four values of $\chi_a$. The phases change where each burst starts and how it oscillates. They hardly change the overall shape of the waveform, which has three bursts separated by the radial period of about $670$, followed by the ringdown.

The radial phase $U_a$ determines the lengths of the last and second-to-last whirls. As in Fig.~\ref{fig:itp_Ua}, the last burst is the longest for $U_a=0.001$. For $U_a=0.999$, the second-to-last burst is the longest instead. The separatrix crossing moves accordingly. For $U_a=0.001$ and $0.25$, the crossings are ingoing and happen during the last whirl, at $u_\times-u_{\rm LR}\approx-122$ and $-131$. For $U_a=0.75$ and $0.999$, they are outgoing and happen during the second-to-last whirl, at $-677$ and $-739$. The case $U_a=0.5$ is close to $U_a\approx0.493$, where $\delta\mathcal{E}_a=0$. Its separatrix crossing happens outside the whirls, where the waveform is milder than in the bursts.

The polar phase $\chi_a$ changes the polar motion during each whirl. A shift $\chi_a\to\chi_a+\pi$ reflects the polar motion about the equatorial plane, $\cos\theta\to-\cos\theta$. Under this shift, $u_\times$ changes by less than $1$. The two waveforms in each panel still differ, since the observer at $\theta_{\rm obs}=\pi/6$ is not in the equatorial plane. Comparing the two columns, a change of $\chi_a$ by $\pi/2$ changes the modulation within the bursts as well as the peak amplitude.

Next, we fix $(a, \mu, U_a, \chi_a) = (0.9, 10^{-5}, 0.5, \pi/3)$ and change the eccentricity and inclination. The results are shown in Fig.~\ref{fig:waveform_shapes}. For the equatorial orbits with $x=\pm1$, there is no polar motion and $\chi_a$ plays no role. At $e=0.1$, the orbit is nearly spherical. Since $r_3$ and $r_4$ are close, the whirl is not distinct. The waveform is a nearly monochromatic signal modulated by the small eccentricity. For the inclined orbits, it is also modulated by the polar motion. As the eccentricity increases, the apocenter moves outward and the radial period becomes longer. The waveform then splits into bursts around the whirls. The radial period grows from about $270$ for $(e,x)=(0.1,1)$ to about $2000$ for $(0.85,-1)$. The same three apocenters of the backward extension therefore cover a much longer time, and the horizontal ranges of the panels grow accordingly.

The inclination mainly changes the amplitude and the frequency. The prograde orbits give larger amplitudes and denser oscillations than the retrograde ones. This is because the separatrix of a prograde orbit lies closer to the \gls{BH}. For $e=0.85$, we have $p_{\rm sep}=3.27$, $4.76$, $8.91$, and $10.95$ for $x=1$, $0.5$, $-0.5$, and $-1$. A prograde orbit can stay stable closer to the \gls{BH}. It whirls at a smaller radius with a higher frequency and radiates more strongly. For $e=0.85$, the peak amplitude of $rh_+/\mu$ decreases from about $1.8$ at $x=1$ to about $0.9$ at $x=-1$.

Figure~\ref{fig:spin_waveforms} shows the impact of the spin, from the Schwarzschild limit to the fiducial $a=0.9$, with the other parameters of the fiducial trajectory. A higher spin gives a denser zoom-whirl structure. For the prograde orbit with $x=0.5$, the separatrix moves inward as the spin increases, from $p_{\rm sep}=6+2e=7.7$ at $a=0$ to $4.76$ at $a=0.9$. The particle then whirls at a smaller radius, where frame dragging also increases its azimuthal frequency. The radial period becomes shorter, from $1230$ at $a=0$ to $1090$, $910$, and $670$ for $a=0.3$, $0.6$, and $0.9$. Within the $1500$ shown in the left panels, the waveform of $a=0$ therefore contains only two bursts, while that of $a=0.9$ contains three. The separatrix crossing also moves closer to the \gls{LR} crossing as the spin increases, from $u_\times-u_{\rm LR}=-162.7$ at $a=0$ to $-128.4$ at $a=0.9$.

The right panels show the ringdown and the late-time tail. After the \gls{LR} crossing, $|rh/\mu|$ first decays exponentially by about four orders of magnitude over roughly $150$--$200$. It then follows a power-law tail, which is still at the level of $10^{-6}$ at $u-u_{\rm LR}=1000$. Different spins have different \gls{QNM} frequencies, so the ringdown content also differs. For example, the fundamental $(2,2)$ mode has $\omega_{220}^{\rm QNM}=0.3737-0.0890i$ at $a=0$ and $0.6716-0.0649i$ at $a=0.9$. A detailed analysis of the ringdown and the tail of these waveforms is given in our companion Letters~\cite{CompanionQNM,CompanionTail}.

Finally, we check the impact of the mass ratio $\mu$ in Fig.~\ref{fig:mass_ratio}, keeping the other fiducial parameters fixed. The mass ratio enters the trajectory only through the magnitude of the fluxes. Since $\langle\diff\mathcal{E}/\diff\lambda\rangle\propto\mu$ in Eq.~\eqref{eq:itp_energy_balance}, and similarly for $\mathcal{L}_z$ and $\mathcal{Q}$, a larger $\mu$ makes the orbit evolves faster. The window $(\delta\mathcal{E}_-,\delta\mathcal{E}_+)$ scales with $\mu$ and so does $\delta\mathcal{E}_a$ at fixed $U_a$. Equation~\eqref{eq:itp_whirl_time} then predicts that the final whirl shrinks logarithmically as $\mu$ increases,
\begin{equation}\label{eq:results_whirl_mu}
    u_{\rm LR}-u_\times\approx\Gamma_{r_2}\ln\frac{1}{\mu}+{\rm const},
\end{equation}
where
\begin{equation}\label{eq:results_gamma_r2}
    \begin{aligned}
        &\Gamma_{r_2}=\frac{\Gamma(r_2)}{\sqrt{R''(r_2)/2}},\\
        &\Gamma(r_2)=\frac{1}{\Lambda_\theta}\int_0^{\Lambda_\theta}\left.\frac{\diff t}{\diff\lambda}\right|_{r=r_2}\diff\lambda.
    \end{aligned}
\end{equation}
Here $\Lambda_\theta$ is the Mino-time period of the polar motion. The whirl timescale $\Gamma_{r_2}$ is the coefficient of Eq.~\eqref{eq:itp_whirl_time}. With the constants of motion at the end of the transition, the fiducial trajectory has $r_2=2.5745$ and $\Gamma_{r_2}=11.12$. The whirl should then grow by $\Gamma_{r_2}\ln10=25.6$ for every decade of decrease in $\mu$.

The interval between the dotted and dashed lines in Fig.~\ref{fig:mass_ratio} grows from $78.5$ at $\mu=10^{-3}$ to $179.7$ at $\mu=10^{-7}$. For smaller $\mu$, the last burst contains more whirl cycles. The durations in the bottom right panel lie on a straight line in $\log_{10}\mu$ with a slope of $-25.3$ per decade. This agrees with the prediction of Eq.~\eqref{eq:results_whirl_mu} to about $1\%$. The amplitude of $rh_+/\mu$ is almost the same for all $\mu$, as expected for linear perturbations.

\section{Discussion}
\label{sec:discussion}

In this section, we test the robustness of the \gls{ITP} trajectories and examine the two window functions in our model. One turns on the source integral in Eq.~\eqref{eq:numerics_switch_on}. The other one turns off the fluxes in Eqs.~\eqref{eq:itp_energy_evolution} and~\eqref{eq:itp_carter_evolution}. Finally, we discuss how to connect the \gls{ITP} model with the adiabatic \gls{EMRI} trajectory and waveform. This would give the full waveform from far away from the central black hole until the plunge.

\subsection{The robustness of the \gls{ITP} model}
\label{sec:discussion_robustness}

Here we test the two modeling choices of Sec.~\ref{sec:itp}, the radiation profiles and the radial force prescription. We distribute the averaged fluxes along the orbit with the quadrupole profiles in Eqs.~\eqref{eq:itp_energy_profile} and~\eqref{eq:itp_angular_momentum_profile}. They mimic the instantaneous radiation that should be obtained from a \gls{SF} calculation.\footnote{We also compare our waveforms with the critical plunges in Schwarzschild of Ref.~\cite{Lhost:2026tpII}, computed with the Regge-Wheeler-Zerilli equations, for separatrix eccentricities from $0.1$ to $0.9$. Without any tuning, the peak amplitude of the $(2,2)$ mode agrees with theirs to a relative difference below $10^{-6}$, and the peak time agrees within $2\times10^{-4}$. Up to an overall sign from the two conventions, the $(2,2)$, $(2,1)$, $(3,3)$, $(3,2)$, and $(3,1)$ modes over $-20\le u-u_{\rm LR}\le130$ differ by less than $2.3\times10^{-6}$ of the peak amplitude. This confirms that the waveform engine of \GenericITP~ reproduces an independent frequency-domain calculation to high accuracy.} 

\begin{figure}[t]
    \centering
    \includegraphics[width=\columnwidth]{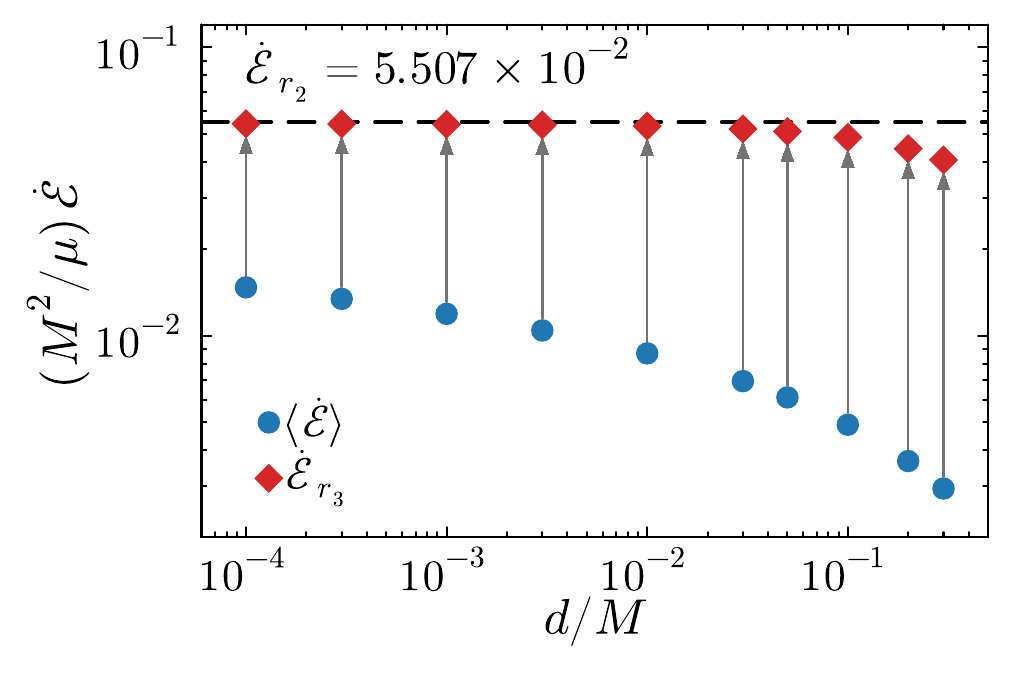}
    \caption{Averaged energy flux $\langle\dot{\mathcal{E}}\rangle$ and the pericenter flux $\dot{\mathcal{E}}_{r_3}$ of the fiducial orbit as functions of $d$. The arrows connect each pair. The dashed line marks the flux $\dot{\mathcal{E}}_{r_2}$ of the unstable spherical orbit at $r_2$.}
    \label{fig:discussion_pericenter}
\end{figure}

We first test the profiles in the limit $d\to0$, where $d=p-p_{\rm sep}$ is the distance to the separatrix. As $d$ decreases, the particle whirls near $r_2$ for a longer time. The averaged fluxes then approach the fluxes of the unstable spherical orbit at $r_2$, which we can compute directly using the \gls{SN}-\gls{IBP} formalism. For $0<d\ll 1$, the eccentric orbit undergoes a long whirl. We then apply the profiles to obtain the instantaneous fluxes at the pericenter $r_3$. For the energy flux, this gives
\begin{equation}\label{eq:discussion_pericenter_flux}
    \dot{\mathcal{E}}_{r_3}=\langle\dot{\mathcal{E}}\rangle\frac{\overline{s_E}(r_3)}{\langle s_E\diff t/\diff\lambda\rangle/\Gamma},
\end{equation}
where $\overline{s_E}(r_3)$ is the profile at $r=r_3$ averaged over the polar motion in coordinate time. Figure~\ref{fig:discussion_pericenter} shows this test for the fiducial orbit. The averaged flux $\langle\dot{\mathcal{E}}\rangle$ is much smaller than the flux of the spherical orbit, $\dot{\mathcal{E}}_{r_2}=5.51\times10^{-2}$, because the particle spends only part of the radial cycle near the pericenter. After we apply the profile, the pericenter flux $\dot{\mathcal{E}}_{r_3}$ comes close to $\dot{\mathcal{E}}_{r_2}$. It gets closer as $d$ decreases. The difference is $11\%$ at $d=10^{-1}$, $3.2\%$ at $d=10^{-2}$, and $1.3\%$ at $d=10^{-4}$. The quadrupole profile therefore gives a pericenter flux close to the spherical-orbit flux near the separatrix.

Next, we perturb the profile and look at the change of the trajectory. We quantify it by the coordinate time from the separatrix crossing to the \gls{LR} crossing, $\Delta t=t_{\rm LR}-t_\times$. In the first test, we add the 1\gls{PN} correction of the instantaneous fluxes to the profiles~\cite{Kidder:1995zr}, multiplied by $0.1$. We scale the 1\gls{PN} term by $0.1$ to test a small perturbation in the strong-field regime. In the second test, we replace the weight $s_E$ of the radial force in Eq.~\eqref{eq:itp_radial_force} by $s_L$. Table~\ref{tab:discussion_robustness} lists the changes of $\Delta t$. Both tests change $\Delta t$ by at most $0.8\%$.

The trajectory is therefore robust under small perturbations of the profiles. Our construction involves no manual choice of where the transition begins. In earlier prescriptions, the final trajectory is sensitive to this choice~\cite{Becker:2024xdi}. This is because the forward evolution goes from the stable region to the unstable region. Near the separatrix, the inverse of the Jacobian in Eq.~\eqref{eq:numerics_pex_map} diverges. Any small change in the initial condition is then drastically amplified. The backward evolution goes from the unstable side to the stable side, where the amplification is absent. In our model, the fluxes act continuously and the profiles only distribute them along the orbit, so the trajectory is insensitive to where the transition begins. 

\begin{table}[t]
\caption{Changes of $\Delta t=t_{\rm LR}-t_\times$ for $\mu=10^{-5}$ and $\chi_a=\pi/3$. The second column is $\Delta t$ of the original model at $U_a=0.2$. The middle two columns are the tests of Sec.~\ref{sec:discussion_robustness}, the 1\gls{PN} correction of the profiles and the $s_L$ weight of the radial force. The last three columns are the tests of Sec.~\ref{sec:discussion_window}, where the turn-off function $\sigma(r)$ starts at $r_2$, and at one third and one quarter of the distance from $r_{\rm LR}$ to $r_2$. The last five columns give the largest $|\delta\Delta t|$ over the sampled $U_a$.}
\label{tab:discussion_robustness}
\begin{ruledtabular}
\begin{tabular}{ccccccc}
 & & \multicolumn{2}{c}{Profiles} & \multicolumn{3}{c}{Turn-off from}\\
\cline{3-4}\cline{5-7}
$(a,e,x)$ & $\Delta t$ & 1\gls{PN} & $s_L$ & $r_2$ & $1/3$ & $1/4$\\
\hline
$(0.9,0.85,0.5)$ & $124.0$ & $0.33$ & $0.48$ & $6\times10^{-5}$ & $5\times10^{-6}$ & $7\times10^{-6}$\\
$(0.9,0.85,1)$ & $105.6$ & $0.84$ & $0.23$ & $1\times10^{-4}$ & $1\times10^{-5}$ & $2\times10^{-5}$\\
$(0.9,0.85,-0.5)$ & $189.1$ & $0.19$ & $0.81$ & $2\times10^{-5}$ & $5\times10^{-6}$ & $9\times10^{-6}$\\
$(0.9,0.5,0.5)$ & $166.6$ & $0.98$ & $0.90$ & $4\times10^{-5}$ & $3\times10^{-5}$ & $5\times10^{-5}$\\
$(0.9,0.1,0.5)$ & $327.7$ & $1.31$ & $0.14$ & $1\times10^{-3}$ & $3\times10^{-4}$ & $5\times10^{-4}$\\
$(0.3,0.85,0.5)$ & $146.1$ & $0.20$ & $0.79$ & $8\times10^{-6}$ & $2\times10^{-6}$ & $3\times10^{-6}$\\
\end{tabular}
\end{ruledtabular}
\end{table}

\subsection{The window functions}
\label{sec:discussion_window}

There are two window functions in our pipeline. The function $\mathcal{W}(\lambda)$ in Eq.~\eqref{eq:numerics_switch_on} turns on the source integral. The function $\sigma(r)$ in Eqs.~\eqref{eq:itp_energy_evolution} and~\eqref{eq:itp_carter_evolution} turns off the fluxes. 
If we push $\Lambda_{\rm w}$ in Eq.~\eqref{eq:numerics_switch_on} to zero, $\mathcal{W}(\lambda)$ reduces to a Heaviside step at $\lambda_{\rm c}$. The source is then turned on abruptly. As in the Gibbs phenomenon, the sharp edge adds high-frequency noise to the waveform.

The abrupt turn-on also breaks the symmetry of the source, which affects the late-time tail. For an \gls{ISCO} plunge, the orbit is quasicircular before the transition. The contributions of the early cycles then average out. An abrupt turn-on breaks this cancellation. For $a=0.9$, it produces a spurious tail about $10^6$ times larger than the physical tail of the $(2,2)$ mode. The spurious tail disappears only with a backward extension of more than $10$ orbits and a smooth window longer than $8$ orbits. We discuss the tail and its dependence on the turn-on in the companion Letter~\cite{CompanionTail}.

The turn-off function is
\begin{equation}\label{eq:discussion_sigma}
    \begin{aligned}
        &\sigma(r)=\mathcal{S}\left(\frac{r-r_{\rm LR}}{r_{\rm f}-r_{\rm LR}}\right),\\
        &\mathcal{S}(y)=\begin{cases}1, & y\geq1,\\ \dfrac{e^{-1/y}}{e^{-1/y}+e^{-1/(1-y)}}, & 0<y<1,\\ 0, & y\leq0,\end{cases}
    \end{aligned}
\end{equation}
with $r_{\rm f}=(r_2+r_{\rm LR})/2$. After the separatrix crossing, the particle is still driven by the fluxes at the separatrix, i.e., the fluxes of the unstable spherical orbit at $r_2$. The function $\sigma$ then switches them off smoothly between $r_{\rm f}$ and $r_{\rm LR}$. We choose $\sigma$ as a function of $r$ rather than of $\lambda$, $t$, or $u$. Near the \gls{LR}, the motion approaches a plunging geodesic. To test the robustness of this setting, we start the turn-off at $r_2$, at one third, and at one quarter of the distance from $r_{\rm LR}$ to $r_2$. As listed in Table~\ref{tab:discussion_robustness}, $\Delta t$ changes by at most $10^{-3}$. The result is not sensitive to where the transition ends. This agrees with the finding of Ref.~\cite{Becker:2024xdi} for eccentric equatorial orbits.

\subsection{The connection with the long inspiral}
\label{sec:discussion_inspiral}

In principle, we can extend the orbit backward as long as we want, for example over millions of cycles. However, \gls{EMRI} waveform calculations usually evolve the inspiral forward in time. We therefore need a way to connect the two. Once the backward extension enters the adiabatic region, it belongs to the same class of inspiral trajectories as the forward evolution. We only need to match the constants of motion and the phases to connect the two trajectories.

The hard part is to connect the waveforms. The adiabatic waveform is built on the discrete frequencies of the quasi-periodic source~\cite{Hughes:2021exa}, while the \gls{ITP} waveform uses a continuous spectrum. Connecting them needs a separate treatment. We leave it as a future direction. It would give a complete waveform of the long inspiral with transition-to-plunge and the final ringdown.

\section{Conclusions}
\label{sec:conclusions}

In this paper, we develop the formalism to construct generic \gls{ITP} trajectories and to compute their \gls{GW} waveforms at infinity using the frequency-domain \gls{SN}-\gls{IBP} method. Together with several useful numerical algorithms, we implement the formalism in the new \julia\ package \GenericITP. It computes the waveforms quickly and precisely.

For the trajectory near the separatrix, we use a radiation profile based on the Peters--Mathews formula, which distributes the averaged fluxes over one radial cycle and preserves their averages. This captures the main feature of an eccentric orbit, which radiates most near the pericenter, and gives a more detailed picture of the transition. It also helps us understand the physical process of the transition, such as the migration of the roots of the radial geodesic equation. This picture leads to a natural parametrization of the transition by the six parameters $(a,e,x,\mu,U_a,\chi_a)$.

The \gls{SN}-\gls{IBP} formalism fits such numerical trajectories well. With the newly developed \gls{ISEM} radial solver, it provides a fast and precise way to compute the waveforms. One trajectory is constructed in about $0.1\,$s, and the waveform of one $(\ell,m)$ mode takes about $30\,$s. Large-scale computation is therefore feasible.

With these tools, we produce a large set of waveforms. For the fiducial parameters $(a,e,x,\mu,U_a,\chi_a)=(0.9,0.85,0.5,10^{-5},0.2,\pi/3)$, we study the convergence in $\ell$, the dynamics of the evolving \gls{ITP} trajectory, and how it shapes the waveform. We also scan the parameter space. Different orbital shapes lead to different waveform morphologies. The details of the whirl are also imprinted on the waveform.

We test the robustness of our model with the time interval between the separatrix crossing and the \gls{LR} crossing. Under small perturbations of the radiation profiles and the radial force, this interval barely changes. The trajectory is also insensitive to where the transition begins or ends. 

We believe that this work opens a window to the waveform of an \gls{EMRI} after its long inspiral. Several directions follow from it. One is the connection between the long inspiral and the \gls{ITP}, which would give the complete waveform. Another is the extension to larger mass ratios with higher post-adiabatic orders. These future directions deserve further investigation, both for a deeper understanding of the plunge and for future \gls{LISA} observations and data analysis.

\begin{acknowledgments}
Y.~Y.~acknowledges the support from the Leinweber Graduate Fellowship at Caltech.
R.~K.~L.~L.~acknowledges the support by the Ministry of Education, Culture, Sports, Science and Technology and the Japan Society for the Promotion of Science. 
We thank Devin Becker and Scott Hughes for helpful comments on the manuscript.
The computations presented here were conducted in the Resnick High Performance Computing Center, a facility supported by Resnick Sustainability Institute at the California Institute of Technology.
The authors acknowledge the use of OpenAI's ChatGPT (versions 5.4 -- 6.0) in the early development of \GenericITP, and Anthropic's Claude (Fable 5.2 and Opus 5.5) in optimizing the codes.
\end{acknowledgments}

\appendix
\section{Derivations for the ITP trajectory}
\label{app:itp}

In this appendix, we derive the separatrix energy, the whirl duration, the evolution of $\mathcal{L}_z$, and the polar motion of the forced orbit used in Sec.~\ref{sec:itp}.

\subsection{Separatrix energy}
\label{app:itp_separatrix}

Expanding Eq.~\eqref{eq:itp_radial_potential} gives the quartic polynomial
\begin{multline}\label{eq:app_R_poly}
    R(r)=(\mathcal{E}^2-1)r^4+2r^3+\left[a^2(\mathcal{E}^2-1)-\mathcal{L}_z^2-\mathcal{Q}\right]r^2\\
    +2\left[(\mathcal{L}_z-a\mathcal{E})^2+\mathcal{Q}\right]r-a^2\mathcal{Q}.
\end{multline}
For a bound orbit, $R(r)=(1-\mathcal{E}^2)(r_4-r)(r-r_3)(r-r_2)(r-r_1)$. Comparing the coefficients of $r^3$ and $r^0$ gives
\begin{align}
    &r_1+r_2+r_3+r_4=\frac{2}{1-\mathcal{E}^2},\label{eq:app_vieta_sum}\\
    &r_1r_2r_3r_4=\frac{a^2\mathcal{Q}}{1-\mathcal{E}^2}.\label{eq:app_vieta_product}
\end{align}
At the separatrix, $r_2=r_3=p_{\rm sep}/(1+e)$ and $r_4=p_{\rm sep}/(1-e)$. Equation~\eqref{eq:app_vieta_product} then gives
\begin{equation}
    r_1=\frac{a^2\mathcal{Q}(1-e)(1+e)^2}{(1-\mathcal{E}^2)\,p_{\rm sep}^3}.
\end{equation}
Inserting it into Eq.~\eqref{eq:app_vieta_sum} and using $2/(1+e)+1/(1-e)=(3-e)/(1-e^2)$, we obtain
\begin{equation}
    2-\frac{a^2\mathcal{Q}(1-e)(1+e)^2}{p_{\rm sep}^3}=(1-\mathcal{E}^2)\frac{(3-e)\,p_{\rm sep}}{1-e^2},
\end{equation}
which is Eq.~\eqref{eq:itp_separatrix_energy}. For $a=0$, it reduces to the Schwarzschild result $\mathcal{E}_{\rm sep}^2=(p-2-2e)(p-2+2e)/[p(p-3-e^2)]$ with $p_{\rm sep}=6+2e$.

As a function of $(\mathcal{L}_z,\mathcal{Q})$, the separatrix energy is defined by the double root,
\begin{align}
    &R(r_2;\mathcal{E}_{\rm sep},\mathcal{L}_z,\mathcal{Q})=0,\label{eq:app_double_root_R}\\
    &\partial_rR(r_2;\mathcal{E}_{\rm sep},\mathcal{L}_z,\mathcal{Q})=0.\label{eq:app_double_root_dR}
\end{align}
Varying Eq.~\eqref{eq:app_double_root_R} gives
\begin{equation}
    \partial_rR\,\diff r_2+\partial_\mathcal{E}R\,\diff\mathcal{E}_{\rm sep}+\partial_{\mathcal{L}_z}R\,\diff\mathcal{L}_z+\partial_\mathcal{Q}R\,\diff\mathcal{Q}=0.
\end{equation}
The first term vanishes by Eq.~\eqref{eq:app_double_root_dR}. Solving for $\diff\mathcal{E}_{\rm sep}$ gives Eq.~\eqref{eq:itp_separatrix_energy_variation}. The partial derivatives of $R$ are
\begin{equation}\label{eq:app_R_partials}
\begin{aligned}
    \partial_\mathcal{E}R&=2P(r^2+a^2)+2a\Delta(\mathcal{L}_z-a\mathcal{E}),\\
    \partial_{\mathcal{L}_z}R&=-2aP-2\Delta(\mathcal{L}_z-a\mathcal{E}),\\
    \partial_\mathcal{Q}R&=-\Delta.
\end{aligned}
\end{equation}

\subsection{Whirl duration}
\label{app:itp_whirl}

Consider an orbit with a small offset $\delta\mathcal{E}$ from the separatrix at fixed $(\mathcal{L}_z,\mathcal{Q})$. Near the double root, we expand $R$ to second order in $\xi=r-r_2$ and to first order in $\delta\mathcal{E}$,
\begin{align}
    R(r)&\approx\frac{1}{2}R''(r_2)\,\xi^2+\partial_\mathcal{E}R(r_2)\,\delta\mathcal{E}\nonumber\\
    &\equiv \kappa^2\xi^2+\epsilon,
\end{align}
with $\kappa^2=R''(r_2)/2>0$ and $\epsilon=\partial_\mathcal{E}R(r_2)\,\delta\mathcal{E}$. For $\delta\mathcal{E}>0$, $\epsilon>0$ and the particle passes over the barrier. The Mino time spent in $|\xi|<\Xi$ is
\begin{align}
    \Delta\lambda&=\int_{-\Xi}^{\Xi}\frac{\diff\xi}{\sqrt{\kappa^2\xi^2+\epsilon}}=\frac{2}{\kappa}\,{\rm arcsinh}\frac{\kappa\Xi}{\sqrt{\epsilon}}\nonumber\\
    &\approx\frac{1}{\kappa}\ln\frac{1}{|\delta\mathcal{E}|}.
\end{align}
For $\delta\mathcal{E}<0$, $\epsilon<0$ and the particle turns at $\xi_0=\sqrt{|\epsilon|}/\kappa$. The time from $\xi=\Xi$ to the turning point and back is
\begin{equation}
    \Delta\lambda=\frac{2}{\kappa}\,{\rm arccosh}\frac{\Xi}{\xi_0}\approx\frac{1}{\kappa}\ln\frac{1}{|\delta\mathcal{E}|}.
\end{equation}
In both cases, we drop the terms that do not depend on $\delta\mathcal{E}$. During the whirl the particle stays near $r_2$, so $\diff t/\diff\lambda$ can be replaced by its average over the polar motion at $r_2$, $\Gamma(r_2)$. This gives Eq.~\eqref{eq:itp_whirl_time}.

For the transition, $\delta\mathcal{E}$ in Eq.~\eqref{eq:itp_whirl_time} is the offset at the pericenter passage. Over one radial cycle, radiation reaction changes $\delta\mathcal{E}$ by an amount that depends on $\delta\mathcal{E}_a$ only at higher order in $\mu$. The offset at the last pericenter passage is therefore proportional to $\delta\mathcal{E}_a-\delta\mathcal{E}_-$, which vanishes at the lower end of the window. The offset at the second-to-last pericenter passage is proportional to $\delta\mathcal{E}_+-\delta\mathcal{E}_a$. With the definition of $U_a$, we have $\delta\mathcal{E}_a-\delta\mathcal{E}_-\propto U_a$ and $\delta\mathcal{E}_+-\delta\mathcal{E}_a\propto1-U_a$, which gives Eq.~\eqref{eq:itp_radial_phase_whirl}.

\subsection{On-shell condition and the evolution of $\mathcal{L}_z$}
\label{app:itp_onshell}

Along the forced orbit, $(\diff r/\diff\lambda)^2=R(r;\mathcal{E},\mathcal{L}_z,\mathcal{Q})$ still holds, with $\mathcal{E}$, $\mathcal{L}_z$, and $\mathcal{Q}$ evolving. Differentiating it with respect to $\lambda$ gives
\begin{multline}
    2\frac{\diff r}{\diff\lambda}\frac{\diff^2r}{\diff\lambda^2}=\partial_rR\frac{\diff r}{\diff\lambda}+\partial_\mathcal{E}R\frac{\diff\mathcal{E}}{\diff\lambda}\\
    +\partial_{\mathcal{L}_z}R\frac{\diff\mathcal{L}_z}{\diff\lambda}+\partial_\mathcal{Q}R\frac{\diff\mathcal{Q}}{\diff\lambda}.
\end{multline}
When we substitute Eq.~\eqref{eq:itp_radial_acceleration} for $\diff^2r/\diff\lambda^2$, the $\partial_rR$ terms cancel, and we obtain Eq.~\eqref{eq:itp_on_shell}. The right-hand side of Eq.~\eqref{eq:itp_on_shell} contains $(\diff r/\diff\lambda)^{-1}$. The force stays finite at the turning points only if the bracket vanishes there. With three independent profiles, this is not guaranteed.

With the force in Eq.~\eqref{eq:itp_radial_force}, the equation remains finite at a turning point. Using $(\diff r/\diff\lambda)^2=R$, Eq.~\eqref{eq:itp_on_shell} becomes
\begin{equation}
    2k_RR\frac{\diff\mathcal{E}}{\diff\lambda}=\partial_\mathcal{E}R\frac{\diff\mathcal{E}}{\diff\lambda}+\partial_{\mathcal{L}_z}R\frac{\diff\mathcal{L}_z}{\diff\lambda}+\partial_\mathcal{Q}R\frac{\diff\mathcal{Q}}{\diff\lambda},
\end{equation}
which has no factor $(\diff r/\diff\lambda)^{-1}$. Solving it for $\diff\mathcal{L}_z/\diff\lambda$ gives Eq.~\eqref{eq:itp_lz_evolution}, with $\partial\mathcal{L}_z/\partial R=1/\partial_{\mathcal{L}_z}R$ and the partial derivatives in Eq.~\eqref{eq:app_R_partials}.

The constant $k_R$ is fixed by the averaged angular momentum flux. Averaging Eq.~\eqref{eq:itp_lz_evolution} over the torus and using $\langle\diff\mathcal{L}_z/\diff\lambda\rangle=\Gamma\langle\dot{\mathcal{L}}_z\rangle$ gives Eq.~\eqref{eq:itp_radial_force_normalization}, so that
\begin{equation}
    k_R=\frac{\Gamma\langle\dot{\mathcal{L}}_z\rangle+\left\langle\dfrac{\partial_\mathcal{E}R\,\diff\mathcal{E}/\diff\lambda+\partial_\mathcal{Q}R\,\diff\mathcal{Q}/\diff\lambda}{\partial_{\mathcal{L}_z}R}\right\rangle}{\left\langle\dfrac{2R\,\diff\mathcal{E}/\diff\lambda}{\partial_{\mathcal{L}_z}R}\right\rangle},
\end{equation}
with $\diff\mathcal{E}/\diff\lambda$ and $\diff\mathcal{Q}/\diff\lambda$ from Eqs.~\eqref{eq:itp_energy_evolution} and~\eqref{eq:itp_carter_evolution} at $\sigma=1$. We evaluate the torus averages in Eq.~\eqref{eq:itp_torus_average} with the radial angle $\psi$, $r=p/(1+e\cos\psi)$, and the polar angle $\chi$. The phases $q_r$ and $q_\theta$ grow linearly in $\lambda$, so $\diff q_r\propto\diff\psi/\dot\psi$ (here dots on $\psi$ and $\chi$ denote derivatives with respect to $\lambda$) and $\diff q_\theta\propto\diff\chi/\dot\chi$. Changing the variables in Eq.~\eqref{eq:itp_torus_average} gives
\begin{equation}
    \langle F\rangle=\frac{\displaystyle\int_0^{2\pi}\!\!\diff\psi\int_0^{2\pi}\!\!\diff\chi\,\frac{F(\psi,\chi)}{\dot\psi\,\dot\chi}}{\displaystyle\int_0^{2\pi}\!\!\diff\psi\int_0^{2\pi}\!\!\diff\chi\,\frac{1}{\dot\psi\,\dot\chi}},
\end{equation}
where $\dot\chi=\diff\chi/\diff\lambda$ is given by Eq.~\eqref{eq:itp_polar_phase} and
\begin{align}
    \dot\psi&=\frac{\diff\psi}{\diff\lambda}\nonumber\\
    &=\sqrt{(1-\mathcal{E}^2)(r-r_1)(r-r_2)}\,\frac{1+e\cos\psi}{\sqrt{1-e^2}}.
\end{align}
The normalization factors $\langle s_E\,\diff t/\diff\lambda\rangle$ and $\langle s_L\,\diff t/\diff\lambda\rangle$ in Eqs.~\eqref{eq:itp_energy_evolution} and~\eqref{eq:itp_carter_evolution} are computed in the same way.

\subsection{Polar motion of the forced orbit}
\label{app:itp_polar}

The source terms need $u^\theta=\Sigma^{-1}\diff\theta/\diff\lambda$ along the forced orbit. With $\cos\theta=\sqrt{z_-}\sin\chi$, both $\chi$ and $z_-$ change with $\lambda$. Differentiating gives
\begin{equation}\label{eq:app_dtheta}
    \frac{\diff\theta}{\diff\lambda}=-\frac{1}{\sin\theta}\left(\sqrt{z_-}\cos\chi\frac{\diff\chi}{\diff\lambda}+\frac{\sin\chi}{2\sqrt{z_-}}\frac{\diff z_-}{\diff\lambda}\right).
\end{equation}
The first term is the geodesic polar velocity with the instantaneous constants. The second term comes from the evolution of the turning point $z_-$. The roots $z_\pm$ in Eq.~\eqref{eq:itp_polar_roots} solve $a^2(1-\mathcal{E}^2)z^2-bz+\mathcal{Q}=0$. Varying this equation and using $2a^2(1-\mathcal{E}^2)z_--b=-\sqrt{b^2-4a^2(1-\mathcal{E}^2)\mathcal{Q}}$ gives
\begin{multline}\label{eq:app_dzminus}
    \frac{\diff z_-}{\diff\lambda}=\frac{1}{\sqrt{b^2-4a^2(1-\mathcal{E}^2)\mathcal{Q}}}\left[(1-z_-)\frac{\diff\mathcal{Q}}{\diff\lambda}-2z_-\mathcal{L}_z\frac{\diff\mathcal{L}_z}{\diff\lambda}\right.\\
    \left.+2a^2\mathcal{E}z_-(1-z_-)\frac{\diff\mathcal{E}}{\diff\lambda}\right].
\end{multline}
The three rates are of order $\mu$, so the second term in Eq.~\eqref{eq:app_dtheta} is suppressed by $\mu$ relative to the first one away from the polar turning points.

\section{The radial Teukolsky equation and the source terms}
\label{app:kernel}

For spin weight $s$, the radial Teukolsky equation reads~\cite{Teukolsky:1973ha,Yin:2025kls}
\begin{equation}\label{eq:teukolsky_radial}
    \Delta^{-s}\frac{\diff}{\diff r}\left(\Delta^{s+1}\frac{\diff R}{\diff r}\right)-V_{\rm T}R=-\mathcal{T}_{\ell m\omega},
\end{equation}
where $R={}_sR_{\ell m\omega}(r)$ and
\begin{equation}\label{eq:teukolsky_potential}
    V_{\rm T}=\lambda-4is\omega r-\frac{K^2-2is(r-1)K}{\Delta}.
\end{equation}
Here $\lambda$ is the angular separation constant, not the Mino time along the orbit. Setting $\mathcal{T}_{\ell m\omega}=0$ gives the homogeneous equation. Its ingoing and upgoing solutions obey the boundary conditions in Eqs.~\eqref{eq:teukolsky_in_asymptotics} and~\eqref{eq:teukolsky_up_asymptotics}.

For $s=-2$, the point-particle source in Eq.~\eqref{eq:I_Teukolsky} is~\cite{Yin:2025kls}
\begin{multline}\label{eq:point_particle_source}
\mathcal{T}_{\ell m\omega}(r)
    =-\mu\int_\gamma\diff \tau\ e^{i\omega t(\tau)-im\varphi(\tau)}\Delta^2\\
    \times\left\{\left(A_{nn0}+A_{n\bar{m}0}+A_{\bar{m}\bar{m}0}\right)
        \delta\bigl(r-r(\tau)\bigr)\right.\\
    +\left[\left(A_{n\bar{m}1}+A_{\bar{m}\bar{m}1}\right)
        \delta\bigl(r-r(\tau)\bigr)\right]'\\
    \left.+\left[A_{\bar{m}\bar{m}2}
        \delta\bigl(r-r(\tau)\bigr)\right]''\right\}_{\theta=\theta(\tau)},
\end{multline}
where\footnote{With the non-unitary \gls{FT} of Eq.~\eqref{eq:waveform_infinity} and the \gls{SWSH} normalization $\int_0^\pi|{}_{-2}S_{\ell m}^{a\omega}|^2\sin\theta\,\diff\theta=1/(2\pi)$, the constant in Eqs.~(B1)--(B2) of Ref.~\cite{Yin:2025kls} is $\mathscr{A}=-1$, which is absorbed into the overall sign of Eq.~\eqref{eq:point_particle_source}. Other commonly used conventions can be found in Table~IV of Ref.~\cite{Yin:2025kls}.}
\begin{subequations}\label{eq:A_terms}
    \begin{align}
        &A_{nn0}=\frac{1}{2}\rho\bar{\rho}^2\mathcal{N}^2\mathscr{L}_1^\dagger\left[\rho^{-4}\mathscr{L}_2^\dagger\left(\rho^3S\right)\right],\label{eq:A_nn0}\\
        &A_{n\bar{m}0}=\bar{\rho}^2\mathcal{N}\bar{\mathcal{M}}\left[\left(\mathscr{L}_2^{\dagger}S\right)\left(\frac{i K}{\Delta}-\rho-\bar{\rho}\right)\right.\label{eq:A_nm0}\\
        &\qquad\qquad\qquad\qquad\qquad \left.-a\sin\theta S\frac{K}{\Delta}\left(\rho-\bar{\rho}\right)\right],\notag\\
        &A_{\bar{m}\bar{m}0}=\frac{1}{2}\bar{\rho}^2\bar{\mathcal{M}}^2S\left[-i\left(\frac{K}{\Delta}\right)_{,r}-\frac{K^2}{\Delta^2}-2i\rho\frac{K}{\Delta}\right],\label{eq:A_mm0}\\
        &A_{n\bar{m}1}=\bar{\rho}^2\mathcal{N}\bar{\mathcal{M}}\left[\mathscr{L}_2^{\dagger}S+i a\sin\theta\left(\rho-\bar{\rho}\right)S\right],\label{eq:A_nm1}\\
        &A_{\bar{m}\bar{m}1}=\bar{\rho}^2\bar{\mathcal{M}}^2S\left(i\frac{K}{\Delta}-\rho\right),\label{eq:A_mm1}\\
        &A_{\bar{m}\bar{m}2}=\frac{1}{2}\bar{\rho}^2\bar{\mathcal{M}}^2S.\label{eq:A_mm2}
    \end{align}
\end{subequations}
Here primes denote derivatives with respect to the field coordinate $r$. In the source coefficients, $S={}_{-2}S_{\ell m}^{a\omega}(\theta)$, $\rho=-(r-ia\cos\theta)^{-1}$, and $\mathscr{L}^\dagger_n=\partial_\theta-m/\sin\theta+a\omega\sin\theta+n\cot\theta$. An overbar denotes complex conjugation. $\mathcal{N}$ and $\bar{\mathcal{M}}$ are given in Eq.~\eqref{eq:velocity_projections}.

Inserting the source into Eq.~\eqref{eq:I_Teukolsky} and integrating by parts transfers the radial derivatives from the delta functions to $R^{\rm in}$. Substituting Eq.~\eqref{eq:snibp_R_Y} and using $\diff\tau=\Sigma\,\diff\lambda$, with $\Sigma=(\rho\bar{\rho})^{-1}=r^2+a^2\cos^2\theta$, gives the three weights in Eq.~\eqref{eq:snibp_kernel}:
\begin{subequations}\label{eq:W_terms}
    \begin{align}
        \tilde{W}_{nn}=&\frac{\bar{\rho}}{2}\mathscr{L}_1^\dagger\left[\rho^{-4}\mathscr{L}_2^\dagger\left(\rho^3 S\right)\right]r^2Y,\label{eq:W_nn}\\
        \tilde{W}_{n\bar{m}}=&-r\frac{\bar{\rho}}{\rho}\left\{\left(\mathscr{L}_2^\dagger S\right)\left(\rho+\bar{\rho}\right)rY\right.\label{eq:W_nm}\\
        &\left.+\left[\mathscr{L}_2^\dagger S+i a\sin\theta\left(\rho-\bar{\rho}\right)S\right]\left(2Y+rY'\right)\right\},\notag\\
        \tilde{W}_{\bar{m}\bar{m}}=&S\frac{\bar{\rho}}{\rho}\biggl[\frac{r^2}{2}Y''+\left(Y+2rY'\right)+\rho r\left(2Y+rY'\right)\biggr],\label{eq:W_mm}
    \end{align}
\end{subequations}
where $Y=Y_{\ell m\omega}^{\rm in}(r)$ and $Y''$ is given by Eq.~\eqref{eq:snibp_Y_definition}.

\section{The \gls{GSN} equation and \gls{ISEM} method}
\label{app:isem}
\subsection{The \gls{GSN} transformation and \gls{GSN} equation}
For a homogeneous mode, let $X={}_sX_{\ell m\omega}[\rs(r)]$ and write $\chi=X/\sqrt{(r^2+a^2)\Delta^s}$. The \gls{GSN} transformation is $\chi=\alpha R+\beta\Delta^{s+1}R'$, where $\alpha(r)$ and $\beta(r)$ depend on the spin weight~\cite{Lo:2023fvv}. Differentiating with respect to $r$ and using the homogeneous form of Eq.~\eqref{eq:teukolsky_radial} gives
\begin{equation}\label{eq:gsn_forward}
    \begin{pmatrix}\chi\\ \chi'\end{pmatrix}=
    \begin{pmatrix}
        \alpha & \beta\Delta^{s+1}\\
        \alpha'+\beta\Delta^s V_{\rm T} & \alpha+\beta'\Delta^{s+1}
    \end{pmatrix}
    \begin{pmatrix}R\\ R'\end{pmatrix}.
\end{equation}
The inverse transformation gives the Teukolsky field directly:
\begin{equation}\label{eq:gsn_inverse}
    R=\frac{(\alpha+\beta'\Delta^{s+1})\chi-\beta\Delta^{s+1}\chi'}{\eta},
\end{equation}
where $\eta$ is the determinant of the matrix in Eq.~\eqref{eq:gsn_forward},
\begin{equation}\label{eq:gsn_eta}
    \eta=\alpha\left(\alpha+\beta'\Delta^{s+1}\right)-\beta\Delta^{s+1}\left(\alpha'+\beta V_{\rm T}\Delta^s\right).
\end{equation}
For the transformations adopted in Ref.~\cite{Lo:2023fvv}, the determinant takes the form
\begin{equation}\label{eq:gsn_eta_polynomial}
    \eta(r)=c_0+\frac{c_1}{r}+\frac{c_2}{r^2}
    +\frac{c_3}{r^3}+\frac{c_4}{r^4}.
\end{equation}
The coefficients $c_0,\ldots,c_4$ depend on the spin weight $s$, the mode parameters, and the choice of transformation. The explicit values for the conventions adopted here are given in Appendix~G of Ref.~\cite{Lo:2023fvv}.

The homogeneous \gls{GSN} equation can then be written as
\begin{equation}\label{eq:gsn_homogeneous}
    \frac{\diff^2 {}_sX_{\ell m\omega}}{\diff \rs^2}-\mathcal{F}(r)\frac{\diff {}_sX_{\ell m\omega}}{\diff \rs}-\mathcal{U}(r){}_sX_{\ell m\omega}=0,
\end{equation}
with the \gls{GSN} potentials
\begin{align}
    \mathcal{F}(r)&=\frac{\Delta F_1}{r^2+a^2},\label{eq:gsn_F}\\
    \mathcal{U}(r)&=\frac{\Delta U_1}{(r^2+a^2)^2}+G^2
    +\frac{\Delta}{r^2+a^2}\left(G'-GF_1\right),\label{eq:gsn_U}
\end{align}
where
\begin{align}
    F_1&=\frac{\eta'}{\eta},\label{eq:gsn_F1}\\
    U_1&=V_{\rm T}+\frac{1}{\beta\Delta^s}
    \left[\left(2\alpha+\beta'\Delta^{s+1}\right)'\right.\notag\\
    &\qquad\left.-F_1\left(\alpha+\beta'\Delta^{s+1}\right)\right],\label{eq:gsn_U1}\\
    G&=\frac{r\Delta}{(r^2+a^2)^2}+\frac{s(r-1)}{r^2+a^2}.\label{eq:gsn_G}
\end{align}

\subsection{The \gls{ISEM} method}
Inspired by Jiang and Han~\cite{Jiang:2025mna}, who solve the homogeneous radial Teukolsky equation using local expansions at the boundaries and iterative Taylor expansions about ordinary points to reach a matching point, we extend this approach to the \gls{GSN} equation. The resulting \gls{ISEM} method also applies to other second-order linear \glspl{ODE} with rational coefficients.

For a nonextremal black hole, we change the variable by defining
\begin{equation}\label{eq:isem_coordinate}
    x=\frac{r-\rp}{r-\rminus},
    \qquad
    r=\frac{\rp-\rminus x}{1-x},
\end{equation}
so that $x=0$ corresponds to the horizon and $x=1$ corresponds to infinity. We also parametrize the spin by $a=\sin\nu$, with $-\pi/2<\nu<\pi/2$, so that $\sqrt{1-a^2}=\cos\nu$. This parametrization simplifies the construction of the coefficients. By defining
\begin{equation}\label{eq:isem_jacobian}
    g(x)\equiv\frac{\diff x}{\diff\rs}
    =\frac{2x\cos\nu}{r(x)^2+a^2},
\end{equation}
we rewrite Eq.~\eqref{eq:gsn_homogeneous} as
\begin{equation}\label{eq:isem_compact}
    \frac{\diff^2X}{\diff x^2}
    +A(x)\frac{\diff X}{\diff x}+B(x)X=0,
\end{equation}
where
\begin{align}
    A(x)&=\frac{1}{g(x)}
    \left[\frac{\diff g}{\diff x}-\mathcal{F}(r(x))\right],\label{eq:isem_A}\\
    B(x)&=-\frac{\mathcal{U}(r(x))}{g(x)^2}.\label{eq:isem_B}
\end{align}
We find that both coefficient functions $A(x)$ and $B(x)$ are rational functions, namely
\begin{equation}\label{eq:isem_rational_coefficients}
    A(x)=\frac{P_A(x)}{Q_A(x)},
    \qquad
    B(x)=\frac{P_B(x)}{Q_B(x)},
\end{equation}
where $P_{A,B}(x)$ and $Q_{A,B}(x)$ are polynomials in $x$. Their coefficients depend on $(s,\lambda,m,\nu,\omega)$ and can be constructed once for each mode. For example, for $s=-2$ and a generic set of mode parameters, we have $P_A(x)=\sum_{i=0}^8p_i^ax^i$, $Q_A(x)=\sum_{i=0}^9q_i^ax^i$, $P_B(x)=\sum_{i=0}^{14}p_i^bx^i$, and $Q_B(x)=\sum_{i=0}^{16}q_i^bx^i$.

For a given set of parameters $(s,\lambda,m,\nu,\omega)$, all polynomial coefficients $\{\bm{p}^a, \bm{q}^a, \bm{p}^b, \bm{q}^b\}$ can be precomputed and reused in the following three local expansions.

Around the horizon $x\to0^+$, we write
\begin{equation}\label{eq:isem_horizon_basis}
    X_{\rm H}^{\pm}(x)=x^{\pm i\zeta}\sum_{n=0}^{\infty}h_n^{\pm}x^n,\quad\zeta=\frac{2\rp(\nu)\omega-m\sin\nu}{2\cos\nu}.
\end{equation}
The minus and plus denote the ingoing and outgoing waves at the horizon, respectively. Expanding $xA=\sum_{j\ge0}a_jx^j$ and $x^2B=\sum_{j\ge0}b_jx^j$ by polynomial division gives, for $\kappa=\pm i\zeta$,
\begin{equation}\label{eq:isem_horizon_recurrence}
    h_n=-\frac{\displaystyle\sum_{j=1}^{n}
    \left[(\kappa+n-j)a_j+b_j\right]h_{n-j}}
    {(\kappa+n)(\kappa+n-1)+a_0(\kappa+n)+b_0},
\end{equation}
for $n\ge1$, with $h_{-1}=0$ and $h_0=1$. 

Near infinity $x\to1^-$, the rank-one irregular singular behavior gives
\begin{equation}\label{eq:isem_infinity_basis}
    X_{\rm I}^{\pm}(x)=e^{\pm\frac{2i\omega\cos\nu}{1-x}}
    (1-x)^{\mp2i\omega}
    \sum_{n=0}^{\infty}d_n^{\pm}(1-x)^n,
\end{equation}
where the plus and minus denote the outgoing and ingoing waves at infinity, respectively. Substitution into Eq.~\eqref{eq:isem_compact} similarly determines $d_n^{\pm}$ recursively, with $d_{-1}^{\pm}=0$ and $d_0^{\pm}=1$.

At an ordinary point $0<x_0<1$, the same precomputed polynomials are shifted algebraically. For example,
\begin{equation}\label{eq:isem_polynomial_shift}
    P(x_0+z)=\sum_{k=0}^{N}\tilde p_kz^k,
    \qquad
    \tilde p_k=\sum_{j=k}^{N}\binom{j}{k}p_jx_0^{j-k},
\end{equation}
where $z=x-x_0$. We expand the solution in $z$ as
\begin{equation}\label{eq:isem_ordinary_solution}
    X(x_0+z)=\sum_{n=0}^{\infty}u_nz^n.
\end{equation}
The recurrence relations for $u_n$ follow in the same way by expanding $A$ and $B$ in $z$ and substituting into Eq.~\eqref{eq:isem_compact}, with $u_{-1}=0$, $u_0=X(x_0)$, and $u_1=\diff X/\diff x|_{x=x_0}$.

We construct the ``in'' solution ${}_sX^{\rm in}_{\ell m\omega}[\rs(x)]$ from the ingoing horizon basis $X^-_{\rm H}$ and both infinity bases $X^\pm_{\rm I}$, and the ``up'' solution ${}_sX^{\rm up}_{\ell m\omega}[\rs(x)]$ from the outgoing infinity basis $X^+_{\rm I}$ and both horizon bases $X^\pm_{\rm H}$, by iterating the selected bases to a common matching point $x_{\rm m}$. At each step, both series, for $X$ and $\diff X/\diff x$, are evaluated at a new center within their radius of convergence to initialize the next ordinary-point expansion in Eq.~\eqref{eq:isem_ordinary_solution}. This process is repeated until $x_{\rm m}$ is reached.

Matching the two solutions and their derivatives at $x_{\rm m}$ gives
\begin{align}
    X^-_{\rm H}(x_{\rm m})
    &=\frac{B_{\rm SN}^{\rm inc}}{B_{\rm SN}^{\rm trans}}X^-_{\rm I}(x_{\rm m})
    +\frac{B_{\rm SN}^{\rm ref}}{B_{\rm SN}^{\rm trans}}X^+_{\rm I}(x_{\rm m}),\label{eq:isem_match_in}\\
    \frac{\diff X^-_{\rm H}}{\diff x}(x_{\rm m})
    &=\frac{B_{\rm SN}^{\rm inc}}{B_{\rm SN}^{\rm trans}}\frac{\diff X^-_{\rm I}}{\diff x}(x_{\rm m})
    +\frac{B_{\rm SN}^{\rm ref}}{B_{\rm SN}^{\rm trans}}\frac{\diff X^+_{\rm I}}{\diff x}(x_{\rm m}),\label{eq:isem_match_in_derivative}\\
    X^+_{\rm I}(x_{\rm m})
    &=\frac{C_{\rm SN}^{\rm ref}}{C_{\rm SN}^{\rm trans}}X^-_{\rm H}(x_{\rm m})
    +\frac{C_{\rm SN}^{\rm inc}}{C_{\rm SN}^{\rm trans}}X^+_{\rm H}(x_{\rm m}),\label{eq:isem_match_up}\\
    \frac{\diff X^+_{\rm I}}{\diff x}(x_{\rm m})
    &=\frac{C_{\rm SN}^{\rm ref}}{C_{\rm SN}^{\rm trans}}\frac{\diff X^-_{\rm H}}{\diff x}(x_{\rm m})
    +\frac{C_{\rm SN}^{\rm inc}}{C_{\rm SN}^{\rm trans}}\frac{\diff X^+_{\rm H}}{\diff x}(x_{\rm m}).\label{eq:isem_match_up_derivative}
\end{align}
By solving these two $2\times2$ linear systems, we obtain $B_{\rm SN}^{\rm inc}/B_{\rm SN}^{\rm trans}$, $B_{\rm SN}^{\rm ref}/B_{\rm SN}^{\rm trans}$, $C_{\rm SN}^{\rm inc}/C_{\rm SN}^{\rm trans}$, and $C_{\rm SN}^{\rm ref}/C_{\rm SN}^{\rm trans}$, independently of the overall normalization of the ``in'' and ``up'' solutions. The global solutions are then constructed as
\begin{align}
    &X^{\rm in}(x)=
    \begin{cases}
        B_{\rm SN}^{\rm trans}X^{-}_{\rm H}(x),&0<x\le x_{\rm m},\\
        B_{\rm SN}^{\rm inc}X^{-}_{\rm I}(x)
        +B_{\rm SN}^{\rm ref}X^{+}_{\rm I}(x),&x_{\rm m}<x<1,
    \end{cases}\label{eq:gsn_in_solution}\\
    &X^{\rm up}(x)=
    \begin{cases}
        C_{\rm SN}^{\rm ref}X^{-}_{\rm H}(x)
        +C_{\rm SN}^{\rm inc}X^{+}_{\rm H}(x),&0<x<x_{\rm m},\\
        C_{\rm SN}^{\rm trans}X^{+}_{\rm I}(x),&x_{\rm m}\le x<1.
    \end{cases}\label{eq:gsn_up_solution}
\end{align}
Then we change the variable back from $x$ to $\rs$, which recovers $X^{\pm}_{\rm H}(\rs\to-\infty) = e^{\pm ik_{\rm H}\rs}$ and $X^{\pm}_{\rm I}(\rs\to+\infty) = e^{\pm i\omega\rs}$, where $k_{\rm H}=\omega-m\Omega_{\rm H}$ and $\Omega_{\rm H}=a/(2\rp)$~\cite{Lo:2023fvv}.
Applying Eq.~\eqref{eq:gsn_inverse} gives the Teukolsky solutions, whose corresponding asymptotic forms are
\begin{align}
    &R^{\rm in}(r)\sim
    \begin{cases}
        B_{\rm T}^{\rm trans}\Delta^{-s}e^{-ik_{\rm H}\rs},&r\to\rp,\\
        B_{\rm T}^{\rm inc}r^{-1}e^{-i\omega\rs}
        +B_{\rm T}^{\rm ref}r^{-2s-1}e^{i\omega\rs},&r\to\infty,
    \end{cases}\label{eq:teukolsky_in_asymptotics}\\
    &R^{\rm up}(r)\sim
    \begin{cases}
        C_{\rm T}^{\rm ref}\Delta^{-s}e^{-ik_{\rm H}\rs}
        +C_{\rm T}^{\rm inc}e^{ik_{\rm H}\rs},&r\to\rp,\\
        C_{\rm T}^{\rm trans}r^{-2s-1}e^{i\omega\rs},&r\to\infty.
    \end{cases}\label{eq:teukolsky_up_asymptotics}
\end{align}
The \gls{GSN} and Teukolsky amplitudes are related by the asymptotic conversion factors of the same transformation. For the $s=-2$ convolution, the auxiliary function $Y^{\rm in}$ then follows from Eq.~\eqref{eq:snibp_R_Y}.

For complex $\omega$, the phase factors grow or decay exponentially at the horizon and infinity, making the amplitude extraction ill-conditioned. Following Ref.~\cite{Lo:2025njp}, we rotate $\rs$ into the complex plane along the directions proportional to $e^{-i\arg\omega}$ at infinity and $e^{-i\arg k_{\rm H}}$ at the horizon, respectively. The coordinate map then gives complex paths in $x$. We match the iterative series along these paths to extract the asymptotic amplitudes, then perform a separate series iteration along the real $x$ axis to reconstruct the radial functions using these amplitudes while limiting cancellation.

For both real and complex frequencies, our \julia\ implementation in \GSNCode{}~\cite{Lo:2023fvv} constructs a radial solution in less than $1\,\mathrm{ms}$ (typically $500\,\mu\mathrm{s}$), while evaluating the constructed solution at one point takes about $1\,\mu\mathrm{s}$. The package also computes \gls{QNM} frequencies and excitation factors. It also includes a dedicated radial solver for exact extremality, $a=\pm1$.\footnote{The \gls{ISEM} method has been the default radial solver since version 0.9.0. Version 0.10.0 added the \gls{QNM} module.}

\bibliography{BHPT}%

\end{document}